\documentclass[floatfix,aps,prb,reprint,superscriptaddress,longbibliography]{revtex4-2}

\usepackage[utf8]{inputenc}
\usepackage[T1]{fontenc}
\usepackage[english]{babel}
\usepackage{booktabs}
\usepackage[version=4]{mhchem}
\usepackage{mathpazo}
\usepackage{siunitx}
\usepackage[none]{hyphenat}
\usepackage{microtype}
\usepackage{mathtools}
\usepackage{tabularx}
\usepackage{multirow}
\usepackage{graphicx}
\graphicspath{{Figures/}{Figures_si/}}
\usepackage{natbib}
\usepackage{float}
\usepackage{placeins}
\usepackage{xcolor}
\usepackage{indentfirst}
\usepackage{amsmath}
\usepackage{longtable}
\usepackage[hidelinks,breaklinks,colorlinks=true,allcolors=blue]{hyperref}
\hypersetup{colorlinks=true,citecolor=blue,urlcolor=blue}

\newcommand{\krAdNUnique}{7{,}354}
\newcommand{\krAdThreshold}{1.24}

\newcommand{\krBiasTopDecile}{$-$8.8}

\newcommand{\krCvMAELGBM}{3.15}

\newcommand{\krCvMAERandCur}{2.66}

\newcommand{\krCvRtwoLGBM}{0.39}

\newcommand{\krCvRtwoRandCur}{0.54}

\newcommand{\krCvRtwosdLGBM}{0.04}

\newcommand{\krDesignTrendNow}{21.8}
\newcommand{\krDesignYear}{2026}
\newcommand{\krDesnipBr}{0.03}

\newcommand{\krDesnipEg}{1.55}
\newcommand{\krDesnipFA}{0.92}

\newcommand{\krDesnipFFRatio}{86}
\newcommand{\krDesnipFracOOD}{69}

\newcommand{\krDesnipJscRatio}{92}

\newcommand{\krDesnipMu}{26.1}
\newcommand{\krDesnipMuOODmax}{26.3}

\newcommand{\krDesnipSd}{0.7}

\newcommand{\krDesnipT}{80}
\newcommand{\krDesnipThick}{800}

\newcommand{\krDesnipVocRatio}{86}
\newcommand{\krDesnipt}{5}
\newcommand{\krDespinBr}{0.05}

\newcommand{\krDespinFA}{0.89}

\newcommand{\krDespinFFRatio}{88}
\newcommand{\krDespinFracOOD}{61}

\newcommand{\krDespinJscRatio}{90}

\newcommand{\krDespinMu}{26.8}
\newcommand{\krDespinMuOODmax}{26.9}

\newcommand{\krDespinSd}{0.6}

\newcommand{\krDespinT}{90}

\newcommand{\krDespinVocRatio}{89}
\newcommand{\krDespint}{10}

\newcommand{\krEgBrRtwo}{0.80}
\newcommand{\krEgModelN}{644}

\newcommand{\krExtSnBias}{2.0}
\newcommand{\krExtSnIn}{2.44}
\newcommand{\krExtSnOut}{3.97}

\newcommand{\krExtTripleIn}{2.73}
\newcommand{\krExtTripleOut}{2.71}
\newcommand{\krFirstYear}{2012}
\newcommand{\krFracCeiling}{64}

\newcommand{\krFracEgComposition}{43}
\newcommand{\krFracEgEstimated}{97}
\newcommand{\krFracEgMeasured}{2.5}
\newcommand{\krFracJVconsistent}{96}

\newcommand{\krFracRowsReplicated}{85}
\newcommand{\krInterTopA}{Fullerene ETL}
\newcommand{\krInterTopB}{Spiro-OMeTAD}
\newcommand{\krInterTopVal}{0.16}
\newcommand{\krLastYear}{2026}
\newcommand{\krLcMAEfull}{4.50}
\newcommand{\krLcMAEhalf}{4.65}
\newcommand{\krLcSlopeLastDecade}{1.53}
\newcommand{\krLeakGapRtwo}{0.23}
\newcommand{\krLeakGapRtwoCsv}{0.15}
\newcommand{\krMaxAbsRhoPCE}{0.44}
\newcommand{\krMaxAbsRhoPCEvar}{fa fraction}
\newcommand{\krMaxReplicates}{1{,}234}
\newcommand{\krMedCs}{9.3}
\newcommand{\krMedCsFA}{17.2}

\newcommand{\krMedFA}{20.0}
\newcommand{\krMedFAMA}{17.6}
\newcommand{\krMedFirstYear}{7.5}
\newcommand{\krMedLastYear}{21.8}
\newcommand{\krMedMA}{12.4}
\newcommand{\krMedSn}{7.9}
\newcommand{\krMedTriple}{17.8}

\newcommand{\krNEnrichRecipes}{21{,}136}
\newcommand{\krNEnrichSig}{21}
\newcommand{\krNEnrichTested}{30}
\newcommand{\krNFeatures}{59}
\newcommand{\krNFinal}{41{,}846}

\newcommand{\krNNomad}{51{,}651}
\newcommand{\krNNomadEgMeasured}{1{,}233}
\newcommand{\krNNomadFinal}{48{,}960}
\newcommand{\krNNomadFinalPapers}{9{,}797}
\newcommand{\krNNomadPapers}{10{,}250}
\newcommand{\krNNomadRecipes}{22{,}864}

\newcommand{\krNRaw}{43{,}398}
\newcommand{\krNRecipes}{11{,}910}

\newcommand{\krNTemporalTest}{9{,}211}
\newcommand{\krNTemporalTestPapers}{2{,}791}

\newcommand{\krNoiseCeiling}{0.61}

\newcommand{\krNoiseSD}{3.24}
\newcommand{\krNomadCeiling}{0.81}
\newcommand{\krNomadFracRowsRep}{71}
\newcommand{\krNomadNoiseSD}{2.47}

\newcommand{\krObsnipMedian}{23.1}

\newcommand{\krObsnipNinetyFive}{26.0}
\newcommand{\krObspinMedian}{23.4}

\newcommand{\krObspinNinetyFive}{26.4}
\newcommand{\krOrAlkali}{2.73}

\newcommand{\krOrBr}{2.11}

\newcommand{\krOrCarbon}{0.06}

\newcommand{\krOrChloride}{0.98}

\newcommand{\krOrCs}{1.57}

\newcommand{\krOrFArich}{5.51}
\newcommand{\krOrFArichhi}{6.13}
\newcommand{\krOrFArichlo}{4.95}
\newcommand{\krOrPEDOT}{0.21}

\newcommand{\krOrQuench}{2.18}

\newcommand{\krOrSAM}{1.26}
\newcommand{\krOrSAMhi}{1.75}
\newcommand{\krOrSAMlo}{0.91}
\newcommand{\krOrSnO}{2.51}

\newcommand{\krOrSpiro}{2.16}

\newcommand{\krOrTwoStep}{0.99}

\newcommand{\krPNineNineBest}{22.8}

\newcommand{\krPceSpikeExcess}{4.3}
\newcommand{\krPceSpikeN}{1{,}304}
\newcommand{\krPgLGBMMAE}{2.90}

\newcommand{\krPgLGBMRtwo}{0.46}
\newcommand{\krPgLGBMRtwosd}{0.02}
\newcommand{\krPgMeanMAE}{4.27}

\newcommand{\krPgRFRtwo}{0.43}

\newcommand{\krPgRidgeRtwo}{0.37}

\newcommand{\krPgSetMDRtwo}{0.44}

\newcommand{\krPgSetMRtwo}{0.34}

\newcommand{\krPgXGBRtwo}{0.44}

\newcommand{\krRandRtwo}{0.69}

\newcommand{\krRecgRtwo}{0.56}

\newcommand{\krRhoEgPCE}{$-$0.18}
\newcommand{\krRhoShapPerm}{0.73}
\newcommand{\krRhoShapXgb}{0.98}
\newcommand{\krRhoYearPCE}{0.41}

\newcommand{\krSentRatioEg}{32}

\newcommand{\krSentShareConc}{93}
\newcommand{\krSentShareEg}{77}

\newcommand{\krSentShareTemp}{81}
\newcommand{\krSentShareThick}{69}

\newcommand{\krShapBrBest}{0.05}
\newcommand{\krShapCsBest}{0.05}
\newcommand{\krShapShareAdd}{4}
\newcommand{\krShapShareComp}{30}
\newcommand{\krShapShareDev}{28}
\newcommand{\krShapShareProc}{23}
\newcommand{\krShapShareStruct}{9}
\newcommand{\krShapShareYear}{7}

\newcommand{\krShapThickBest}{650}
\newcommand{\krShapTopA}{FA fraction}
\newcommand{\krShapTopAVal}{1.04}
\newcommand{\krShapTopB}{Publication year}
\newcommand{\krShapTopBVal}{0.59}
\newcommand{\krShapTopC}{Antisolvent quenching}
\newcommand{\krShapTopCVal}{0.40}
\newcommand{\krShapTopD}{Spiro-OMeTAD}
\newcommand{\krShapTopDVal}{0.36}
\newcommand{\krShapTopE}{DMSO fraction (step 1)}
\newcommand{\krShapTopEVal}{0.35}
\newcommand{\krSqAtBest}{31.8}

\newcommand{\krTestMAE}{3.15}

\newcommand{\krTestRtwo}{0.39}

\newcommand{\krTrendSlope}{1.01}

\newcommand{\krTtMAE}{4.50}

\newcommand{\krTtMAEMean}{6.93}
\newcommand{\krTtMAERidge}{3.92}
\newcommand{\krTtMAEdetr}{3.36}

\newcommand{\krTtRho}{0.54}
\newcommand{\krTtRhodetr}{0.66}
\newcommand{\krTtRtwo}{0.13}

\newcommand{\krTtRtwoRidge}{0.32}
\newcommand{\krTtRtwodetr}{0.43}
\newcommand{\krTtRtwohi}{0.19}
\newcommand{\krTtRtwolo}{0.06}
\newcommand{\krTtTopDecilePrecision}{19}
\newcommand{\krYearCut}{2019}
\newcommand{\krYearMax}{2026}
\newcommand{\krYearMin}{2009}

\newcommand{\pp}{\,pp}

\newcommand{\Voc}{$V_\mathrm{oc}$}
\newcommand{\Jsc}{$J_\mathrm{sc}$}
\newcommand{\FF}{FF}
\newcommand{\Rsq}{$R^{2}$}
\newcommand{\figref}[1]{Fig.~\ref{#1}}
\newcommand{\SIfig}[1]{Supplementary Fig.~#1}

\begin{document}

\title{Learning the efficiency landscape of perovskite solar cells from fifty thousand published devices}

\author{Israel C. Ribeiro}
\email{israelribeiroc7@gmail.com}
\affiliation{``Luiz de Queiroz'' College of Agriculture (ESALQ), University of S\~{a}o Paulo (USP), Av. P\'{a}dua Dias 11, 13418-900 Piracicaba, SP, Brazil}
\affiliation{Laboratory for Chemistry of Novel Materials, University of Mons (UMONS), Place du Parc 20, B-7000 Mons, Belgium}

\date{\today}

\begin{abstract}
The Perovskite Database records the composition, processing and photovoltaic metrics of more than fifty thousand published perovskite solar cells, yet turning this record into design rules is harder than its size suggests. Here we show that two features of the data, column-wise imputation in distributed extracts and the clustering of devices into replicate recipes and publications, inflate the apparent accuracy of machine-learning models of power-conversion efficiency (PCE) and distort the conclusions drawn from them. Re-curating the full open release without imputation (\krNNomadFinal{} devices from \krNNomadFinalPapers{} publications), encoding composition, processing and device architecture as physically interpretable descriptors, and holding out whole publications, we find that gradient-boosted trees explain \krPgLGBMRtwo{} of the variance in PCE between publications, about half of what replicate noise allows, against \krRandRtwo{} under conventional random splitting. Prospective validation on publications after \krYearCut{} exposes a further failure mode: tree ensembles cannot follow the upward drift of the field ($R^{2}$ $=$ \krTtRtwo{}), which a year-detrended target largely repairs ($R^{2}$ $=$ \krTtRtwodetr{}). Shapley attributions and year-stratified odds ratios converge on a consistent picture in which the A-site and halide composition, the choice of transport layers and antisolvent-assisted crystallization from DMSO-containing solutions account for most of the learnable signal, while annealing conditions and additives contribute little once these are fixed. A Bayesian search restricted to the domain supported by data recovers formamidinium-rich, lightly caesium- and bromide-substituted lead-iodide absorbers as the optimum and predicts their efficiency within the envelope of the best published cells. The study provides a leakage-aware protocol and an open, re-runnable workflow for extracting design knowledge from community-scale materials data.
\end{abstract}

\maketitle

\section{Introduction}

Metal-halide perovskite solar cells have progressed from a \SI{3.8}{\percent} dye-sensitized curiosity~\cite{Kojima2009} to certified single-junction efficiencies above \SI{26}{\percent}~\cite{NREL2025,Green2014,CorreaBaena2017} in little more than a decade. This progress was not driven by a single material but by the joint optimization of a vast parameter space: the \ce{$ABX$3} composition and its tolerance to cation and halide mixing~\cite{Jeon2015,Saliba2016,Saliba2016Rb,Eperon2014,Noh2013}, the solution chemistry and crystallization route of the absorber~\cite{Jeon2014,Burschka2013,Kim2019}, the passivation of its surfaces~\cite{Jiang2019,Jeong2021}, and the selective contacts that extract charge~\cite{Min2021,AlAshouri2020,Yoo2021}. Each of these levers interacts with the others, and the outcome of a given recipe is notoriously sensitive to details that rarely reach the methods section of a paper~\cite{Rong2018,Snaith2014}.

The Perovskite Database Project~\cite{Jacobsson2022} was created to make this collective experience searchable. Following the FAIR principles~\cite{Wilkinson2016}, it extracts several hundred fields for every device reported in the literature, from the A-site stoichiometry to the humidity of the glovebox, and currently hosts more than 50,000 entries on the NOMAD infrastructure~\cite{Scheidgen2023}. Such a resource is an obvious target for machine learning (ML), which has repeatedly been proposed as a route to accelerate materials discovery~\cite{Butler2018,Schmidt2019,Raccuglia2016,Lookman2019} and, for perovskites specifically, to predict efficiency and stability from literature data~\cite{Odabasi2019,Hartono2020,Sun2019,Liu2022}. Yet a literature database is not a designed experiment. Devices arrive in clusters of near-identical replicates from the same laboratory; the reporting of key variables is incomplete and non-random; the best-performing recipes are over-represented because they are the ones that get published; and the whole distribution drifts upward with time as the community learns. Each of these features can inflate the apparent accuracy of a predictive model and distort the conclusions drawn from it, a problem recognized across data-driven science under the names of leakage and non-independent validation~\cite{Kaufman2012,Kapoor2023,Roberts2017,Sheridan2013,Meredig2018}.

Here we ask a deliberately modest question: what can be learned, and what cannot, about maximizing the power-conversion efficiency (PCE) of a perovskite solar cell from the Perovskite Database alone? We address it in four steps. First, we audit a widely circulated, pre-cleaned extract of the database and show that column-wise imputation has silently replaced most of its band gaps, thicknesses and annealing conditions, and even part of its target variable, with modal values. Second, we re-curate the full open release without imputation, encode composition, processing and device architecture as physically interpretable descriptors, and establish an empirical noise ceiling from replicate devices. Third, we compare validation protocols of increasing stringency, random, recipe-grouped, publication-grouped and temporal, and quantify how much of the reported predictive skill survives. Fourth, we interpret the surviving model with Shapley attributions and with model-free, year-stratified enrichment statistics, and we use a bootstrapped ensemble to search, within the region of design space that the data support, for the composition and processing choices that maximize the predicted efficiency. The resulting design rules are consistent with the trajectory of record devices, but their uncertainty, and the fraction of variance that no descriptor explains, are themselves among the most useful outputs of the analysis.

\section{Methods}

\subsection{Data sources}

Two data sets are analysed. The first is a pre-cleaned extract of the Perovskite Database (\krNRaw{} records, 20 fields) that was distributed for a prior data-science study; it is used only to characterize the consequences of its cleaning. The second is the complete open release of the Perovskite Solar Cell Database hosted on NOMAD~\cite{Scheidgen2023}, retrieved on 25 October 2026 through the NOMAD API as \krNNomad{} device entries from \krNNomadPapers{} publications. For each entry we extracted the reference metadata (DOI, journal, publication date), the cell geometry and architecture, the stack sequences of the substrate, electron-transport layer (ETL), hole-transport layer (HTL) and back contact, the absorber composition, dimensionality, band gap and its stated basis, thickness and additives, the deposition procedure (number of steps, solvents and mixing ratios, atmosphere, antisolvent quenching, thermal and solvent annealing) and the current--voltage metrics (\Voc, \Jsc, \FF, PCE, illumination spectrum and intensity, certification).

\subsection{Audit of the delivered extract}

For every numerical field we compared the count of records at the modal value with the count at the second most frequent value and with the column median. A ratio far above that expected from rounding, coinciding with the median, identifies values introduced by column-wise imputation rather than measurement (\SIfig{S1}). The PCE field itself was tested in the same way. Records whose target was imputed were discarded and the remaining sentinels were converted to missing values, so that missingness is retained as information for tree-based models rather than replaced by a fictitious measurement.

\subsection{Curation of the full release}

Devices were retained if a PCE was reported, the entry described a single cell rather than a module, illumination was AM1.5 at \SIrange{90}{110}{\milli\watt\per\centi\metre\squared} or unreported, and \SI{0}{\percent} $<$ PCE $\leq$ \SI{28}{\percent}. Band gaps were retained only when the database states that they were measured (absorption onset, Tauc analysis, external quantum efficiency or photoluminescence); values estimated from the composition or copied from the literature (\krFracEgEstimated{}\% of entries) were set to missing. Thickness, annealing temperature and time were parsed from the free-text fields and set to missing outside physically plausible windows. The \Voc\Jsc\FF{} product was compared with the reported PCE as a consistency check (\krFracJVconsistent{}\% within \SI{10}{\percent}). The final set comprises \krNNomadFinal{} devices from \krNNomadFinalPapers{} publications (\krYearMin{}--\krYearMax{}).

\subsection{Descriptors}

The composition strings were parsed into site-resolved molar fractions of the first (bulk) absorber layer: MA, FA, Cs, Rb/K/Na, guanidinium, large organic spacer cations and other species on the A site; Pb, Sn and others on the B site; I, Br, Cl and others on the X site; the A/B and X/B stoichiometric ratios; the number of A-site species; and the Goldschmidt tolerance factor $t$ and octahedral factor $\mu$~\cite{Goldschmidt1926,Travis2016,Bartel2019} computed from Shannon radii~\cite{Shannon1976} and the effective radii of molecular cations~\cite{Kieslich2014}. Processing was encoded by the number of deposition steps, the solvents of the first precursor solution (DMF, DMSO, GBL, NMP, 2-methoxyethanol, other, none), the DMSO volume fraction, the use of a second-step isopropanol solution, the deposition method (spin coating, vapour deposition, blade or slot-die coating, spray coating, sequential two-step), antisolvent quenching and its medium (chlorobenzene, diethyl ether, toluene, ethyl acetate or anisole), the synthesis atmosphere (inert, ambient air, dry air, vacuum, unreported), solvent annealing, and the thermal annealing temperature and time. Additives were encoded as reported/undoped flags, the number of additives, the logarithm of the stated concentration, and eleven chemical families (chlorides, thiocyanates, alkali salts, \ce{SnF2}, acids, ammonium spacers, Lewis bases, polymers, carbon or nanoparticle additives, acetates, water). The device stack was encoded by the architecture (n--i--p or p--i--n), the ETL family (mesoporous and compact \ce{TiO2}, \ce{SnO2}, fullerenes, ZnO, none), the HTL family (spiro-OMeTAD, PTAA, PEDOT:PSS, \ce{NiO_x}, self-assembled monolayers, P3HT, copper compounds, none), the back contact (Au, Ag, carbon, Al/Cu), substrate flexibility and the logarithm of the active area. Three nested descriptor sets were used: material and processing only (M, \krNFeatures{}$+$11 descriptors), M plus device stack (MD), and MD plus the publication year (MDY), the last of which absorbs the community-wide learning curve so that the remaining attributions describe choices available to an experimentalist at a given time.

\subsection{Models and validation}

We compared a mean predictor, ridge regression with median imputation and missingness indicators, random forests~\cite{Breiman2001}, XGBoost~\cite{Chen2016} and LightGBM~\cite{Ke2017} (scikit-learn~\cite{Pedregosa2011} implementations and native libraries). LightGBM hyper-parameters were tuned with the tree-structured Parzen estimator of Optuna~\cite{Akiba2019,Bergstra2011} using an inner five-fold cross-validation grouped by publication, on the development set only. The primary evaluation held out every device published after \krYearCut{} (\krNTemporalTest{} devices from \krNTemporalTestPapers{} publications); the model never sees these publications. Cross-validation on the development set was performed with three partitions of increasing stringency: random $k$-fold, grouped by recipe (identical composition, processing and stack strings) and grouped by publication. Confidence intervals on test metrics were obtained by bootstrap resampling of publications. A noise ceiling for \Rsq{} was estimated as $1-\sigma^{2}_\mathrm{within}/\sigma^{2}_\mathrm{total}$, where $\sigma^{2}_\mathrm{within}$ is the pooled variance of PCE among devices sharing a recipe within a publication. Extrapolation to unseen chemistries was tested by holding out entire A-site families, and a learning curve was computed by subsampling publications. Because tree ensembles cannot predict outside the range of their training targets, a detrended variant was also evaluated on the temporal hold-out: the tuned model was trained on PCE minus the yearly median of the development set, and the trend, extrapolated linearly from the last five development years (slope \krTrendSlope{}\pp{} per year), was added back at prediction time.

\subsection{Interpretation}

Attributions were computed with TreeSHAP~\cite{Lundberg2017,Lundberg2020} on the tuned MDY model refitted to all data, summarized as the mean absolute Shapley value per descriptor and per descriptor group, with pairwise interaction values on a random subset. The robustness of the ranking was checked against XGBoost attributions and against permutation importance on the temporal test set. As a model-free complement, recipes (median PCE per recipe) were labelled as top-decile performers within their publication year, and the association of each binary design choice with that label was estimated as a Mantel--Haenszel odds ratio pooled across years, with Benjamini--Hochberg control of the false-discovery rate~\cite{Benjamini1995}.

\subsection{Inverse design}

A 16-member ensemble of tuned LightGBM models, each trained on a bootstrap sample of publications, provided a predictive mean $\mu$ and spread $\sigma$ for any candidate recipe. Following the temporal analysis, the ensemble was trained on the year-detrended target and the median PCE of the most recent year (\krDesignTrendNow{}\% in \krDesignYear{}) was added back, so that predictions are expressed on the scale of current practice rather than of the training-period average. The design space comprised the Cs fraction, the FA:MA ratio, an optional Rb/K co-cation, the Br fraction (with the band gap predicted from composition by a quadratic model fitted to measured values), thickness, annealing temperature and time, one- or two-step deposition, the solvent system and DMSO fraction, the antisolvent, the atmosphere, solvent annealing and six additive families, for two reference stacks (n--i--p \ce{SnO2}/spiro-OMeTAD/Au and p--i--n self-assembled-monolayer/fullerene/Ag) at the most recent publication year. The lower confidence bound $\mu-\sigma$ was maximized with a multivariate tree-structured Parzen estimator (1,500 evaluations per stack)~\cite{Jones1998,Lookman2019}. Candidates were drawn on the discrete grids that experimentalists use (thickness in \SI{50}{\nano\metre} steps, annealing temperatures in \SI{10}{\celsius} steps, standard annealing times and DMSO fractions, at most one additive family) and constrained to the applicability domain of the data: the mean standardized distance to the five nearest distinct real lead-halide recipes (\krAdNUnique{} unique design vectors) was required not to exceed the 95th percentile of the same quantity among those recipes (\krAdThreshold{}), and candidates beyond it were penalized and reported separately. Separate models for \Voc, \Jsc{} and \FF{} were used to attribute the remaining losses of the selected designs relative to the detailed-balance limit~\cite{Shockley1961,Ruhle2016} computed for the AM1.5G spectrum at the predicted band gap.

\subsection{Reproducibility}

All steps are scripted builders in a fixed project layout; every number quoted in this article is registered once by the analysis and rendered here from a single results file, and every figure is regenerated by the same scripts. The raw data are read-only. Code and curated tables are provided as Supplementary Data.

\section{Results}

\subsection{A pre-cleaned extract is not a clean data set}

\begin{figure*}[tb]
\centering
\includegraphics[width=\linewidth]{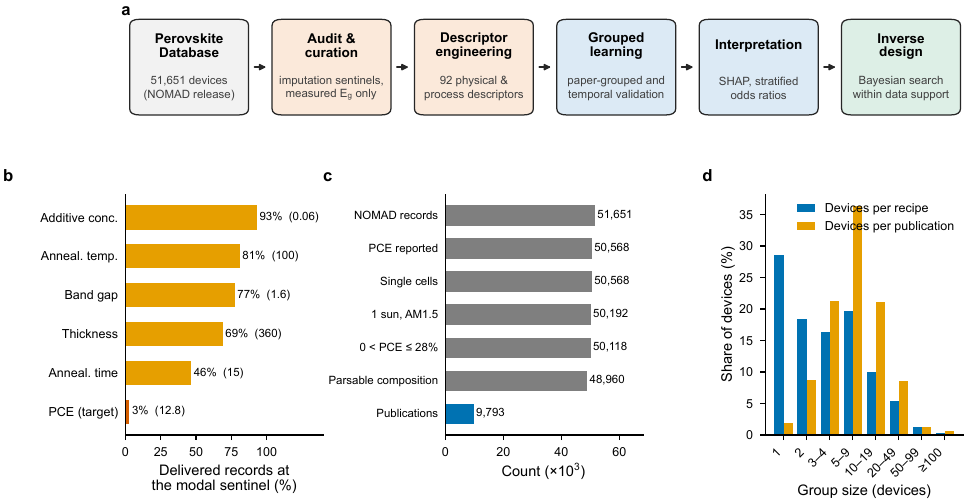}
\caption{\textbf{Workflow and data curation.} (a) The analysis pipeline, from the open Perovskite Solar Cell Database to inverse design. (b) Share of records in a pre-cleaned extract of the database whose value coincides with the column mode (value in parentheses); the coincidence with the column median identifies column-wise imputation, which also affected the target (red). (c) Device attrition during curation of the full release and the number of source publications. (d) Hierarchical structure of the curated release: distribution of devices over recipe sizes (identical composition, processing and stack) and over publication sizes. Most devices belong to a replicate group, which dictates grouped validation.}
\label{fig:workflow}
\end{figure*}

The extract that motivated this study (\krNRaw{} devices, 20 fields) had been prepared by dropping incomplete rows and filling the remaining gaps with column medians and modes, a common and seemingly harmless step. Its consequences are visible in \figref{fig:workflow}b and \SIfig{S1}. In every numerical field the modal value coincides with the column median and towers above the second most frequent value by a factor that rounding cannot explain: \krSentShareEg{}\% of the band gaps equal \SI{1.60}{\electronvolt} (\krSentRatioEg{} times the runner-up), \krSentShareThick{}\% of the thicknesses equal \SI{360}{\nano\metre}, \krSentShareTemp{}\% of the annealing temperatures equal \SI{100}{\celsius}, and \krSentShareConc{}\% of the additive concentrations equal 0.06. Most strikingly, the target itself was imputed: \krPceSpikeN{} devices carry a PCE of exactly \SI{12.8}{\percent}, \krPceSpikeExcess{} times the occupancy of the neighbouring \SI{0.1}{\percent} bins. Because the imputation was performed column by column, the sentinels do not co-occur (pairwise correlations between sentinel indicators are below 0.13), so a filter on complete rows cannot recover the original missingness. A model trained on such data learns that a \SI{1.60}{\electronvolt} gap and a \SI{360}{\nano\metre} film are compatible with any efficiency, and the physical meaning of these descriptors is lost.

A second feature of the extract, inherited from the database itself, matters even more for validation. The \krNFinal{} devices that survive the removal of imputed targets and non-physical values correspond to only \krNRecipes{} distinct recipes; \krFracRowsReplicated{}\% of the devices share their complete input vector with at least one other device, and the largest group contains \krMaxReplicates{} nominally identical cells (\figref{fig:workflow}d). When such data are split at random, the same recipe appears on both sides of the split and the model is rewarded for memorizing it. \figref{fig:validation}a and \SIfig{S5} quantify the effect on the extract: a tuned gradient-boosting model reaches a cross-validated \Rsq{} of \krCvRtwoRandCur{} under random splitting, consistent with values reported for this and similar data sets~\cite{Odabasi2019}, but only \krCvRtwoLGBM{} ($\pm$\krCvRtwosdLGBM{}) when every recipe is confined to one fold, with the mean absolute error (MAE) rising from \krCvMAERandCur{} to \krCvMAELGBM{}\pp. The ranking of algorithms is unchanged by the protocol (tree ensembles outperform ridge regression, which outperforms the mean), but the absolute numbers that a reader would take as the predictive power of the approach are inflated by roughly \krLeakGapRtwoCsv{} units of \Rsq. Reverting the imputed sentinels to missing values changes neither estimate appreciably (\SIfig{S5}a), confirming that the inflation stems from the replicate structure rather than from the imputation. On a held-out set of recipes never seen in training, the tuned model reaches \Rsq{} $=$ \krTestRtwo{} and MAE $=$ \krTestMAE{}\pp. The replicate structure also provides a reference point that is rarely reported: the pooled within-recipe standard deviation of PCE is \krNoiseSD{}\pp, which bounds the achievable \Rsq{} of any model of these inputs at \krNoiseCeiling{}; the grouped estimate corresponds to \krFracCeiling{}\% of that ceiling.

\subsection{The curated release}

\begin{figure*}[tb]
\centering
\includegraphics[width=\linewidth]{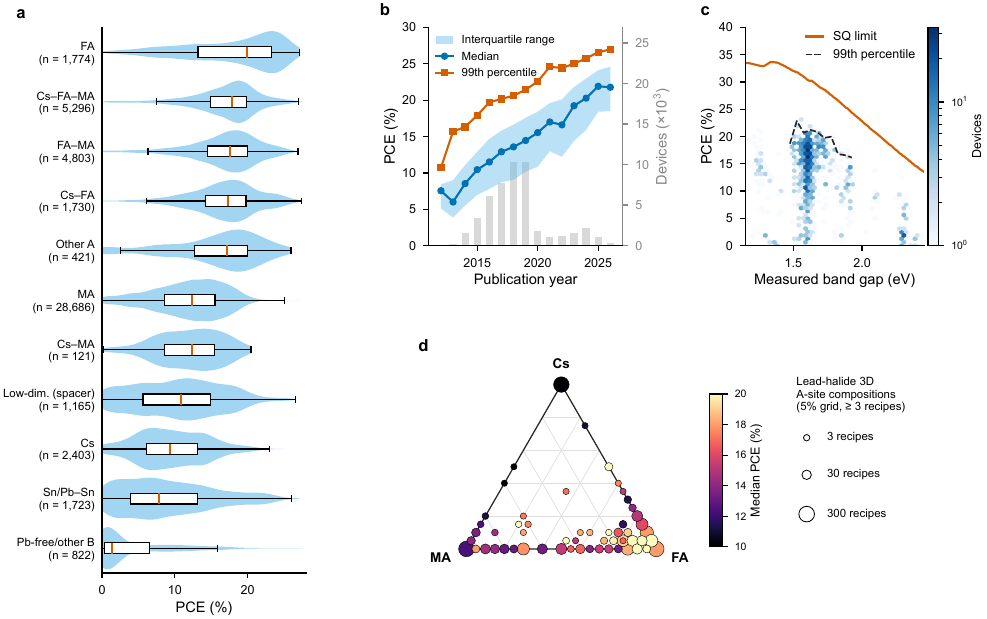}
\caption{\textbf{The efficiency landscape of the curated release.} (a) Distribution of PCE by A-site family (lead-based absorbers unless stated; violins with box plots, medians in red; $n$ per family). (b) Median, interquartile range and 99th percentile of PCE by publication year, with the number of devices per year (bars, right axis). (c) PCE against the measured band gap (devices with a measured gap only; hexagonal bins, logarithmic colour scale), the detailed-balance limit for AM1.5G and the 99th percentile of PCE in \SI{50}{\milli\electronvolt} bins. (d) Median PCE of recipes on the MA--FA--Cs ternary of lead-halide three-dimensional absorbers (compositions rounded to a \SI{5}{\percent} grid; symbol size, number of recipes).}
\label{fig:landscape}
\end{figure*}

The full release behaves differently from its extract. After curation (\figref{fig:workflow}c), \krNNomadFinal{} single-junction cells measured under one sun remain, from \krNNomadFinalPapers{} publications spanning \krYearMin{}--\krYearMax{}; they correspond to \krNNomadRecipes{} distinct recipes when the composition, processing and transport-layer strings are combined, and \krNomadFracRowsRep{}\% of devices belong to a replicate group within their publication (\figref{fig:workflow}d). Only \krNNomadEgMeasured{} devices (\krFracEgMeasured{}\%) carry a band gap that the database flags as measured; for \krFracEgComposition{}\% the value was estimated from the composition, which is why the \SI{1.60}{\electronvolt} plateau of the extract is not a measurement artefact alone but a convention inherited from the database. We therefore treat the band gap as a sparse, measured descriptor and let composition speak for itself elsewhere.

\figref{fig:landscape} summarizes the landscape. The median PCE rises from \krMedFirstYear{}\% in \krFirstYear{} to \krMedLastYear{}\% in \krLastYear{} (Spearman $\rho$ $=$ \krRhoYearPCE{} between year and PCE), and the 99th percentile tracks the certified record with a lag of a few years (\figref{fig:landscape}b). The ordering of chemical families is the one an experimentalist would recognise (\figref{fig:landscape}a): formamidinium-based absorbers, whether pure $\alpha$-FAPbI$_3$ (median \krMedFA{}\%, dominated by recent publications), caesium-stabilized triple-cation (\krMedTriple{}\%), FA--MA (\krMedFAMA{}\%) or Cs--FA (\krMedCsFA{}\%), outperform methylammonium lead iodide (\krMedMA{}\%, by far the most studied), all-inorganic caesium perovskites (\krMedCs{}\%), tin-containing absorbers (\krMedSn{}\%) and low-dimensional or lead-free materials. Among devices with a measured gap (\figref{fig:landscape}c), the best cells cluster between 1.50 and \SI{1.65}{\electronvolt}, where the 99th percentile reaches \krPNineNineBest{}\% against a detailed-balance limit of \krSqAtBest{}\%; the gap itself is only weakly correlated with efficiency ($\rho$ $=$ \krRhoEgPCE{}), because most devices sit far below the limit for reasons unrelated to absorption. On the A-site ternary (\figref{fig:landscape}d) the high-performing region is a narrow band along the MA--FA edge with FA fractions above 0.8 and Cs fractions below 0.15, consistent with the compositions of record devices~\cite{Saliba2016,Jeong2021,Min2021}. No single descriptor correlates with PCE beyond $|\rho|$ $=$ \krMaxAbsRhoPCE{} (\SIfig{S4}); whatever structure the data contain is multivariate.

\subsection{How much of the variance is learnable, and under which protocol}

\begin{figure*}[tb]
\centering
\includegraphics[width=\linewidth]{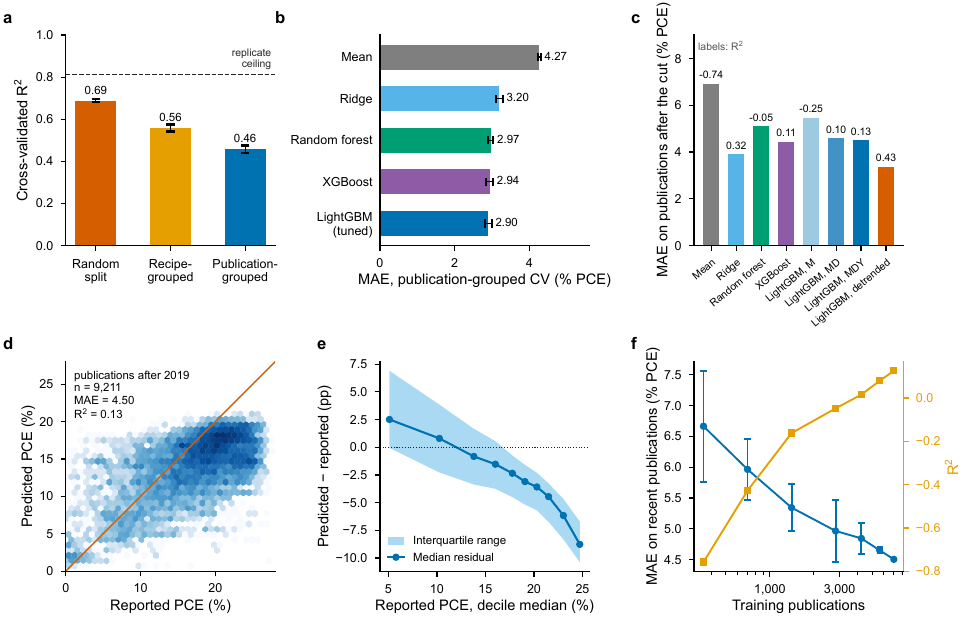}
\caption{\textbf{Predictive performance under increasingly stringent validation.} (a) Cross-validated \Rsq{} of the tuned LightGBM model (all descriptors) on the development set under random, recipe-grouped and publication-grouped five-fold partitions; the dashed line is the replicate noise ceiling. (b) Mean absolute error of the models under publication-grouped cross-validation (error bars, standard deviation over folds). (c) Temporal hold-out: devices from publications after \krYearCut{} (\krNTemporalTest{} devices from \krNTemporalTestPapers{} publications), for each model with all descriptors, for LightGBM with the three nested descriptor sets, and for LightGBM trained on a year-detrended target; the annotation gives \Rsq. (d) Parity plot of the LightGBM model on the temporal hold-out. (e) Median and interquartile range of the residual by decile of reported PCE on the temporal hold-out. (f) Learning curve: error on the temporal hold-out as a function of the number of training publications (three random subsamples per point).}
\label{fig:validation}
\end{figure*}

With the curated release and the full descriptor set, the same experiment as above yields the same lesson on a larger scale (\figref{fig:validation}a). A tuned LightGBM model reaches \Rsq{} $=$ \krRandRtwo{} under random cross-validation, \krRecgRtwo{} when recipes are kept together and \krPgLGBMRtwo{} ($\pm$\krPgLGBMRtwosd{}) when whole publications are held out; the gap of \krLeakGapRtwo{} between the first and last number is the contribution of memorizing recipes and laboratories, not of learning chemistry. The within-publication replicate noise bounds the attainable \Rsq{} at \krNomadCeiling{} (pooled replicate standard deviation \krNomadNoiseSD{}\pp), so the publication-grouped model captures a little more than half of what is in principle learnable from these inputs. Under this protocol all tree ensembles perform similarly (random forest \krPgRFRtwo{}, XGBoost \krPgXGBRtwo{}) and ridge regression is not far behind (\krPgRidgeRtwo{}), whereas the mean predictor has an MAE of \krPgMeanMAE{}\pp{} against \krPgLGBMMAE{}\pp{} for the best model (\figref{fig:validation}b). Adding the device stack to the material and processing descriptors raises the grouped \Rsq{} from \krPgSetMRtwo{} to \krPgSetMDRtwo{}, and the publication year raises it further to \krPgLGBMRtwo{}; the transport layers and contacts are thus as informative as the absorber recipe itself, which matters for any analysis that, like the extract above, omits them.

The most stringent test is prospective: training on publications up to \krYearCut{} and predicting the \krNTemporalTest{} devices published afterwards (\figref{fig:validation}c--e). Here the picture changes qualitatively. The mean of the training period is off by \krTtMAEMean{}\pp{} because the whole distribution has shifted upward, and the tree ensembles, which cannot predict values outside the range they were trained on, systematically under-predict the recent devices: the tuned LightGBM reaches \Rsq{} $=$ \krTtRtwo{} (95\% CI \krTtRtwolo{}--\krTtRtwohi{}) with an MAE of \krTtMAE{}\pp{} and a median residual of \krBiasTopDecile{}\pp{} in the top decile (\figref{fig:validation}e). Ridge regression, which extrapolates the linear trend in publication year, does better in absolute terms (\Rsq{} $=$ \krTtRtwoRidge{}, MAE \krTtMAERidge{}\pp), and a LightGBM model trained on the target detrended by the yearly median, with the trend extrapolated to the hold-out years, recovers most of the deficit (\Rsq{} $=$ \krTtRtwodetr{}, MAE \krTtMAEdetr{}\pp). The ranking information survives the shift better than the magnitudes: the Spearman correlation between predicted and reported PCE on the hold-out is \krTtRho{}, and the devices that the model places in its top decile are \krTtTopDecilePrecision{}\% of the time in the true top decile, about twice the chance rate. The learning curve (\figref{fig:validation}f) is still falling at the full size of the database (MAE \krLcMAEhalf{}\pp{} with half of the publications, \krLcMAEfull{}\pp{} with all), so more data would help, but its slope indicates that doubling the database would improve the prospective error by only about \krLcSlopeLastDecade{}\pp. Holding out entire chemical families (\SIfig{S6}) shows that the model interpolates between families that share constituents (triple-cation absorbers predicted from the rest with MAE \krExtTripleOut{}\pp{} against \krExtTripleIn{}\pp{} when included) but extrapolates poorly to tin-containing absorbers (\krExtSnOut{}\pp{} against \krExtSnIn{}\pp, with a mean over-prediction of \krExtSnBias{}\pp), whose photophysics the lead-based majority does not represent.

\subsection{What the model has learned}

\begin{figure*}[tb]
\centering
\includegraphics[width=\linewidth]{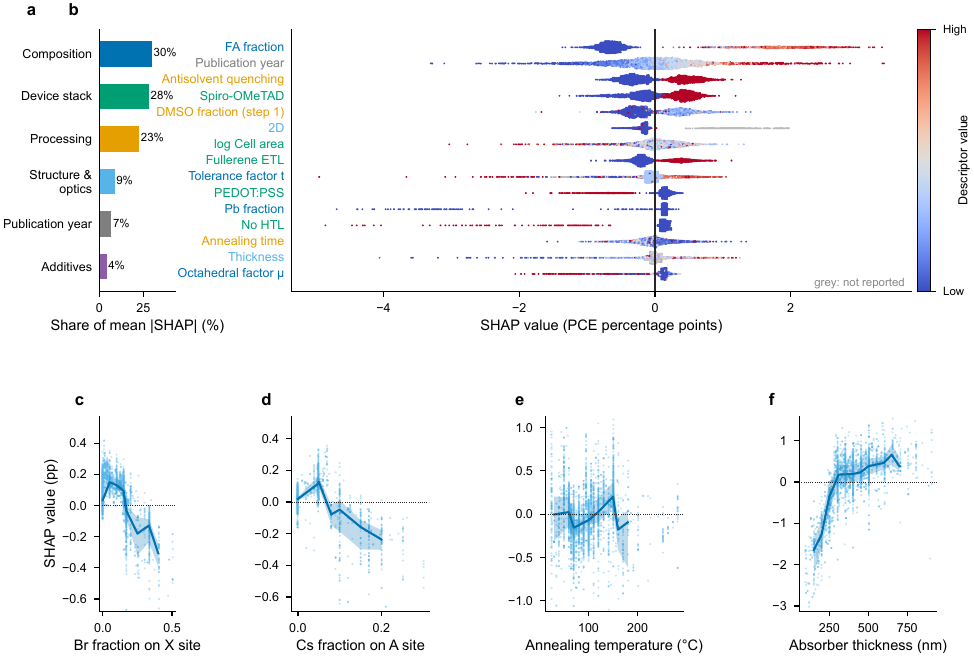}
\caption{\textbf{Shapley attributions of the tuned model.} (a) Share of the total mean absolute SHAP value by descriptor group. (b) Distribution of SHAP values for the fifteen most important descriptors on 10,000 random devices; the colour encodes the descriptor value (grey, not reported) and the vertical spread the local density. (c--f) SHAP dependence on the Br fraction (lead-halide absorbers), the Cs fraction, the annealing temperature and the absorber thickness; lines and bands are the median and interquartile range in bins.}
\label{fig:shap}
\end{figure*}

Shapley attributions of the tuned model refitted to all data (\figref{fig:shap}) apportion the predicted PCE among descriptor groups as composition (\krShapShareComp{}\%), device stack (\krShapShareDev{}\%), processing (\krShapShareProc{}\%), film structure and optics (\krShapShareStruct{}\%), publication year (\krShapShareYear{}\%) and additives (\krShapShareAdd{}\%). The ranking of individual descriptors is robust to the learning algorithm (Spearman $\rho$ $=$ \krRhoShapXgb{} against XGBoost attributions, \SIfig{S9}) and the five leading descriptors are, in order, the \krShapTopA{} (mean $|$SHAP$|$ $=$ \krShapTopAVal{}\pp), the \krShapTopB{} (\krShapTopBVal{}\pp), \krShapTopC{} (\krShapTopCVal{}\pp), the \krShapTopD{} hole-transport layer (\krShapTopDVal{}\pp) and the \krShapTopE{} (\krShapTopEVal{}\pp). The beeswarm (\figref{fig:shap}b) shows the direction of each effect: FA-rich A sites, antisolvent quenching, spiro-OMeTAD and fullerene contacts, DMSO in the precursor and thicker films raise the prediction, whereas PEDOT:PSS hole contacts, the absence of a hole-transport layer, partial substitution of lead, two-dimensional phases and bromide-rich halide sites lower it, each by a few tenths of a percentage point to a few percentage points. These are the ingredients of the recipes that moved the field between 2014 and 2020~\cite{Jeon2014,Jeon2015,Saliba2016,Min2021}, and the model has recovered them from the literature without being told.

The dependence plots (\figref{fig:shap}c--f) reveal the shape of the compositional window. The contribution of bromide is positive up to a fraction of about \krShapBrBest{} and turns negative beyond 0.15--0.2, the region where the band gap opens, halide segregation sets in~\cite{Hoke2015} and the current loss outweighs the voltage gain. The contribution of caesium peaks near \krShapCsBest{} and decreases monotonically beyond 0.1, matching the 5--10\% Cs loading of stabilized triple-cation absorbers~\cite{Saliba2016}. The thickness dependence rises steeply up to \SI{300}{\nano\metre} and saturates between 500 and \SI{700}{\nano\metre} (optimum of the binned median at \krShapThickBest{}\,nm), consistent with the diffusion lengths of high-quality films~\cite{Stranks2013}; the annealing temperature has a broad optimum around \SI{100}{\celsius} with a penalty above \SI{150}{\celsius}, as expected for the decomposition of organic cations, but its contribution is small compared with the composition and contacts. Pairwise interactions (\SIfig{S8}), computed from a compact surrogate of the tuned model, are small compared with the main effects; the strongest couple the two transport layers (\krInterTopA{} $\times$ \krInterTopB{}, \krInterTopVal{}\pp, i.e., the architecture as a whole rather than either contact alone) and the FA fraction with the publication year, the tolerance factor and the dimensionality, which express that the benefit of a formamidinium-rich A site is realised only in phase-stabilized three-dimensional films and grew as the field learned to stabilize them.

\subsection{Model-free evidence}

\begin{figure*}[tb]
\centering
\includegraphics[width=0.66\linewidth]{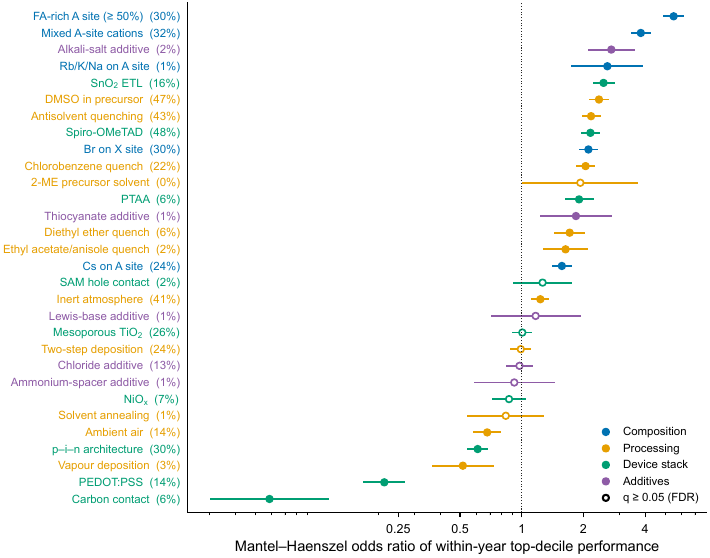}
\caption{\textbf{Design choices enriched among top-decile recipes.} Mantel--Haenszel odds ratios (points) with 95\% confidence intervals (lines) that a lead-halide recipe with the given choice belongs to the top decile of PCE of its publication year (\krNEnrichRecipes{} recipes, \krNEnrichTested{} choices; prevalence in parentheses). Filled symbols are significant after false-discovery-rate control ($q < 0.05$); colours denote descriptor groups.}
\label{fig:enrichment}
\end{figure*}

Because Shapley values describe a model, not the data, we checked the main conclusions with a statistic that involves no model at all. For each publication year, recipes in the top decile of PCE were compared with the rest, and the association of each binary design choice with top-decile membership was pooled across years as a Mantel--Haenszel odds ratio (\figref{fig:enrichment}); \krNEnrichSig{} of the \krNEnrichTested{} choices are significant after false-discovery-rate control. The picture agrees with the attributions. An FA-rich A site is the single strongest marker of a top recipe (odds ratio \krOrFArich{}, 95\% CI \krOrFArichlo{}--\krOrFArichhi{}), followed by mixed A-site cations, alkali-salt additives (\krOrAlkali{}), the \ce{SnO2} electron contact (\krOrSnO{}), DMSO in the precursor solution, antisolvent quenching (\krOrQuench{}), spiro-OMeTAD (\krOrSpiro{}) and the presence of bromide on the X site (\krOrBr{}), which in top recipes is almost always a small fraction. Caesium incorporation is enriched more modestly (\krOrCs{}), two-step deposition and chloride additives are neutral (\krOrTwoStep{} and \krOrChloride{}), and PEDOT:PSS hole contacts (\krOrPEDOT{}) and carbon back contacts (\krOrCarbon{}) are strongly depleted among the best devices of any year. The self-assembled-monolayer hole contacts of recent p--i--n cells are enriched but not yet significantly so (\krOrSAM{}, CI \krOrSAMlo{}--\krOrSAMhi{}), a reminder that the database lags the frontier by a few years. Stratification by year matters: without it, every choice that became common after 2018 would appear beneficial simply because later devices are better.

\subsection{Inverse design within the data support}

\begin{figure*}[tb]
\centering
\includegraphics[width=\linewidth]{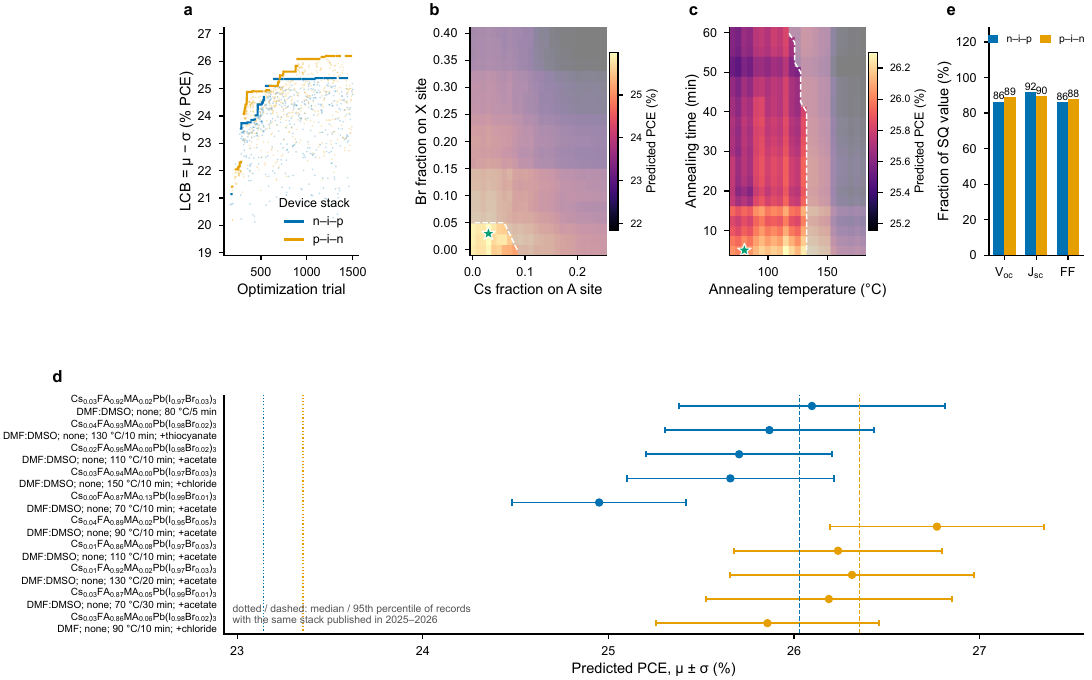}
\caption{\textbf{Inverse design within the applicability domain.} (a) Lower confidence bound ($\mu-\sigma$) of the ensemble prediction against optimization trial for the two reference stacks (points, in-domain candidates; lines, running best). (b, c) Predicted PCE around the best n--i--p design as a function of the Cs and Br fractions (b) and of the annealing temperature and time (c); greyed regions lie outside the applicability domain (dashed boundary); the star marks the optimum. (d) Top five distinct in-domain designs per stack with the ensemble mean and spread; dotted and dashed lines are the median and 95th percentile of PCE among database devices with the same stack from the two most recent years. (e) Predicted \Voc, \Jsc{} and \FF{} of the best design of each stack as a fraction of the detailed-balance value at its band gap.}
\label{fig:design}
\end{figure*}

Finally, we asked the detrended ensemble which recipe maximizes the predicted efficiency, for a conventional n--i--p stack (\ce{SnO2}/spiro-OMeTAD/Au) and for a p--i--n stack with a self-assembled-monolayer hole contact and a fullerene electron contact, while remaining inside the region where the data support a prediction (\figref{fig:design}). The search converges on the same chemistry for both stacks: a formamidinium-dominated A site (FA fraction \krDesnipFA{}--\krDespinFA{}) with a few percent of caesium and of rubidium or potassium, a bromide fraction of \krDesnipBr{}--\krDespinBr{}, hence a band gap of \krDesnipEg{}\,eV close to the \SI{1.55}{\electronvolt} of stabilized $\alpha$-FAPbI$_3$, a thick film (\krDesnipThick{}\,nm) grown by two-step sequential deposition from a DMF:DMSO precursor without antisolvent, and a mild anneal (\krDesnipT{}\,$^\circ$C for \krDesnipt{}\,min and \krDespinT{}\,$^\circ$C for \krDespint{}\,min); the predicted efficiencies are \krDesnipMu{} $\pm$ \krDesnipSd{}\% for the n--i--p stack and \krDespinMu{} $\pm$ \krDespinSd{}\% for the p--i--n stack. This is, almost line by line, the recipe of the record single-junction cells of 2021--2023~\cite{Jeong2021,Min2021,Yoo2021}, and the predicted values coincide with the 95th percentile (\krObsnipNinetyFive{}\% and \krObspinNinetyFive{}\%) of the devices with the same stacks published in the two most recent years of the database, well above their medians (\krObsnipMedian{}\% and \krObspinMedian{}\%); the ensemble spread of about \krDesnipSd{}\pp{} measures the density of data around the optimum, not the reproducibility of a laboratory, which the replicate analysis puts at \krNomadNoiseSD{}\pp. The two-dimensional slices (\figref{fig:design}b, c) show a flat optimum: within the domain, the predicted PCE varies by less than one percentage point over the Cs and Br fractions explored and over annealing conditions between 90 and \SI{150}{\celsius}, with a penalty for long anneals at high temperature. Most of the design space proposed by the optimizer lies outside the data support (\krDesnipFracOOD{}\% and \krDespinFracOOD{}\% of the candidates for the two stacks), and the best out-of-domain candidates were predicted at \krDesnipMuOODmax{}\% and \krDespinMuOODmax{}\%, only marginally above the in-domain optima: the model does not extrapolate towards a new record, it identifies the centre of the region where good devices have been made. The attribution of the remaining loss (\figref{fig:design}e) is informative nonetheless. For both designs the predicted \Jsc{} reaches \krDesnipJscRatio{}--\krDespinJscRatio{}\% of the detailed-balance value at the predicted gap, \Voc{} \krDesnipVocRatio{}--\krDespinVocRatio{}\% and \FF{} \krDesnipFFRatio{}--\krDespinFFRatio{}\%, so that the gap to the limit is shared almost equally between non-radiative voltage loss and resistive or recombination losses in the fill factor, the two quantities that interface passivation and contact engineering have targeted in the most recent records~\cite{Jiang2019,Jeong2021,AlAshouri2020}.

\section{Discussion}

Three numbers frame what the Perovskite Database can deliver for the prediction of efficiency: the \Rsq{} of \krRandRtwo{} obtained by random splitting, the \krPgLGBMRtwo{} obtained when publications are held out, and the ceiling of \krNomadCeiling{} set by replicate noise. The first is the number most studies report~\cite{Odabasi2019}, and it is the least meaningful, because the same laboratory, batch and often the same substrate appear on both sides of the split. The second is the honest estimate of how well the recorded inputs predict the outcome of a laboratory that has not contributed to the training set, and it says that roughly half of the between-laboratory variance in PCE is explained by what the literature records, while the other half, together with the replicate scatter, is tied to variables the database does not contain: precursor purity and age, humidity during spin coating, the quality of the transport layers and the thousand details that distinguish a group that reaches \SI{24}{\percent} from one that reaches \SI{18}{\percent} with the same recipe~\cite{Rong2018}. The learning curve shows that more data of the same kind would narrow this gap slowly. The remedy is not a bigger table but a richer one, and the database schema already allows it; what is missing is the reporting discipline, which this analysis may help to motivate by making the cost of missing fields visible.

The prospective test adds a caution specific to a field that is still improving. Tree ensembles are bounded by the best outcome they have seen, and they under-predicted the devices of the last five years by several percentage points, with the largest errors for the best cells, exactly the ones one would want to anticipate. A linear model with a year term extrapolated better, and a tree model fitted to a detrended target recovered most of the deficit; the composition of the drift (new contacts, new passivation strategies, new precursor chemistries) is itself a design signal that the database records only partially. Any claim that a model trained on this database can identify next year's record should therefore be read against the \krTtRtwo{} of the raw model and the \krTtRtwodetr{} of the detrended one, and against a top-decile precision of \krTtTopDecilePrecision{}\%. What the model does reliably is rank: the Spearman correlation of \krTtRho{}--\krTtRhodetr{} on unseen recent publications is sufficient to prioritize experiments, which is how such models are most useful in practice~\cite{Lookman2019,Sun2019,Liu2022}.

Within these limits the design knowledge extracted is coherent and quantitative. The attributions and the model-free odds ratios agree that the choice of absorber family and of the transport-layer stack dominate, that antisolvent quenching and DMSO coordination are the processing choices that matter most, and that annealing conditions and additives, which receive a great deal of attention in individual papers, carry little weight once the former are fixed. This is not because they are unimportant but because their optimal values are narrow, well known and already adopted by most groups, so that they no longer discriminate between devices; the database measures the marginal value of a choice given current practice, not its absolute physical importance. The compositional window it identifies, FA fractions above 0.8, Cs between 0.03 and 0.1, Br below 0.15, and films of 500--700\,nm, is the window in which the certified records of the last five years were set~\cite{Jeong2021,Min2021,Yoo2021}, and the model reaches it from the literature of 2014--2019 alone. The enrichment of alkali-salt additives and the depletion of PEDOT:PSS and carbon contacts likewise reproduce the trajectory of the field~\cite{Saliba2016Rb,AlAshouri2020}. The ordering of the groups, composition above stack above processing, also explains why the pre-cleaned extract, which lacked the device stack, could not have found a credible optimum: it was missing the second most informative set of variables.

The inverse design should be read as a map of the empirical frontier rather than as a prediction of a new record. Its optimum is a known composition, processed in a known way, in a conventional stack; the ensemble spread of a few tenths of a percentage point reflects the density of data around it, and the loss analysis attributes the distance to the detailed-balance limit mostly to fill factor and open-circuit voltage, i.e., to non-radiative recombination and contact losses that the database describes only through the identity of the layers. The practical value of such a map lies in two of its properties: it quantifies how far a proposed recipe is from the region where predictions are trustworthy, and it provides a calibrated prior for active learning, in which each new experiment is chosen to be informative rather than merely promising~\cite{Lookman2019,Jones1998}. Extrapolation beyond the frontier, to tin-based or lead-free absorbers, to new contacts or to tandem sub-cells, is where the database is thinnest and the model least reliable, as the family hold-out shows.

Finally, the audit of the delivered extract carries a general lesson for data-driven materials science. Imputation by column statistics is a default in many software pipelines; applied to a materials database it manufactured \SI{1.60}{\electronvolt} band gaps for three quarters of the devices and \SI{12.8}{\percent} efficiencies for a thousand of them, invisibly to any downstream model. Replicate and laboratory structure is universal in literature-derived data, and random cross-validation on it is a leakage test, not a generalization test~\cite{Kaufman2012,Kapoor2023,Roberts2017,Sheridan2013}. We suggest five practices for the reuse of community databases: keep missing values missing, group validation by source, add a temporal hold-out when the field is moving, report the replicate ceiling with every \Rsq, and stratify associations by time before calling them design rules.

\section{Conclusions}

We have re-examined what machine learning can extract from the largest open record of perovskite solar cells. A pre-cleaned extract of the Perovskite Database was shown to contain imputed values in most of its physical fields and in part of its target, and the replicate structure of the database was shown to inflate conventional accuracy estimates by about \krLeakGapRtwo{} units of \Rsq. On the re-curated full release, gradient-boosted trees explain \krPgLGBMRtwo{} of the variance in efficiency between publications against a replicate ceiling of \krNomadCeiling{}, rank unseen recent devices with a Spearman correlation of \krTtRhodetr{} once the temporal drift of the field is removed, and attribute the learnable signal, in order, to the absorber composition, the device stack and the crystallization route. The model-free odds ratios confirm these conclusions, and a Bayesian search within the data support places the optimum at formamidinium-rich, lightly caesium- and bromide-substituted lead iodide, the composition of today's record cells. The remaining variance, and the inability of any model to anticipate the next advance, define the boundary of what literature mining can do and point to richer reporting, not larger tables, as the way to move it. The workflow is open and re-runnable; every number in this article is rendered from a single results file produced by the scripts.

\begin{acknowledgments}
The author thanks the USP-ESALQ/PECEGE specialization programme in Data Science and Analytics, within which this study was conceived, and the Perovskite Database Project and NOMAD teams for maintaining the open data on which it rests.
\end{acknowledgments}

\section*{Data availability}
The Perovskite Solar Cell Database is openly available on NOMAD (\url{https://nomad-lab.eu/prod/v1/gui/search/perovskite-solar-cells-database}). The curated tables, model outputs and the full analysis code that regenerates every figure and number of this article are provided as Supplementary Data.

\clearpage
\onecolumngrid
\appendix
\setcounter{figure}{0}
\renewcommand{\thefigure}{S\arabic{figure}}
\setcounter{table}{0}
\renewcommand{\thetable}{S\arabic{table}}
\setcounter{equation}{0}
\renewcommand{\theequation}{S\arabic{equation}}
\begin{center}
{\large\bfseries Supplementary Information}
\end{center}

\section{Audit of the delivered extract}

\begin{figure}[htbp]
\centering
\includegraphics[width=\linewidth]{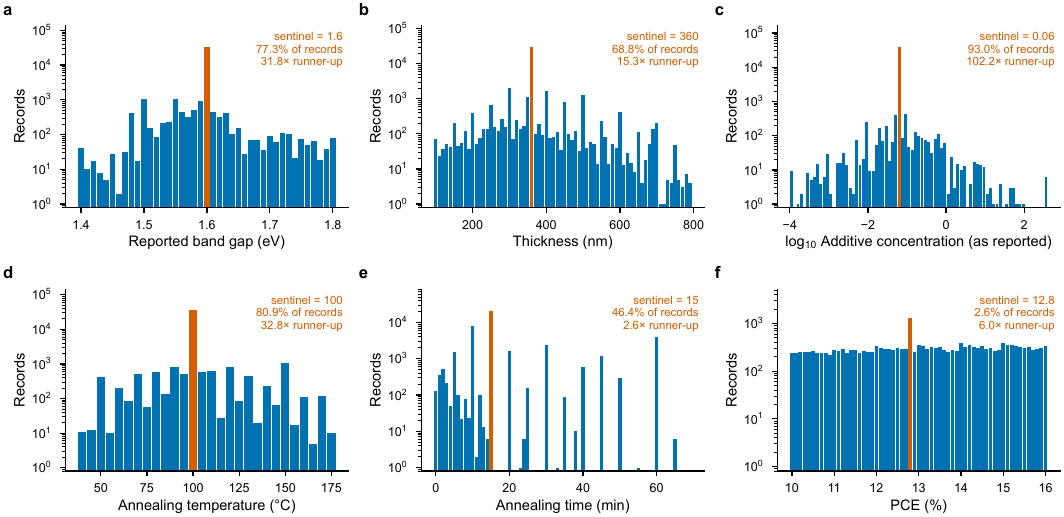}
\caption{\textbf{Imputation sentinels in the delivered extract.} Histograms (logarithmic counts) of the numerical fields of the pre-cleaned extract (\krNRaw{} records). The bin containing the modal value is highlighted in orange; the annotation gives the share of records at that value and its excess over the second most frequent value. (a) Band gap, (b) absorber thickness, (c) additive concentration (as reported, logarithmic axis), (d) annealing temperature, (e) annealing time and (f) the target, PCE. In every field the mode coincides with the column median, the signature of column-wise median imputation. The PCE spike at \SI{12.8}{\percent} comprises \krPceSpikeN{} records, \krPceSpikeExcess{} times the occupancy of the neighbouring bins.}
\label{fig:S1}
\end{figure}

Table~\ref{tab:sentinel} lists the audit statistics and Table~\ref{tab:attr_csv} the attrition of records during the curation of the extract. Pairwise Pearson correlations between the six sentinel indicators are all below 0.13 (the largest, 0.33, is between the annealing temperature and time indicators), which shows that the imputation was performed field by field and that the original pattern of missingness cannot be recovered by selecting complete records.

\section{Curation of the full release}

\begin{figure}[htbp]
\centering
\includegraphics[width=0.6\linewidth]{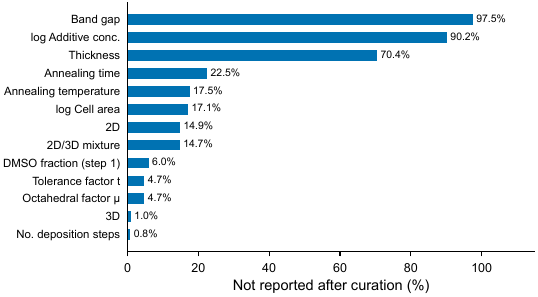}
\caption{\textbf{Descriptor completeness after curation of the full release.} Share of the \krNNomadFinal{} curated devices for which each descriptor is not reported. Missing values are passed to the tree models as such; no imputation is performed.}
\label{fig:S2}
\end{figure}

The full release was retrieved from NOMAD as raw upload archives (five uploads, \krNNomad{} entries). Table~\ref{tab:attr_nomad} gives the attrition, Table~\ref{tab:egbasis} the stated basis of the reported band gaps and Fig.~\ref{fig:S2} the share of devices for which each descriptor is not reported after curation. The \Voc\Jsc\FF{} product agrees with the reported PCE within \SI{10}{\percent} for \krFracJVconsistent{}\% of the devices for which all four quantities are reported; the remaining disagreements are dominated by fill factors reported in percent rather than as fractions and by rounding.

\section{Descriptors}

Table~\ref{tab:descriptors} lists every descriptor with its group. The tolerance factor is $t=(r_A+r_X)/[\sqrt{2}(r_B+r_X)]$ and the octahedral factor $\mu=r_B/r_X$, with site-averaged radii; both are left undefined when the composition contains a species without a tabulated radius.

\section{Data landscape}

\begin{figure}[htbp]
\centering
\includegraphics[width=0.6\linewidth]{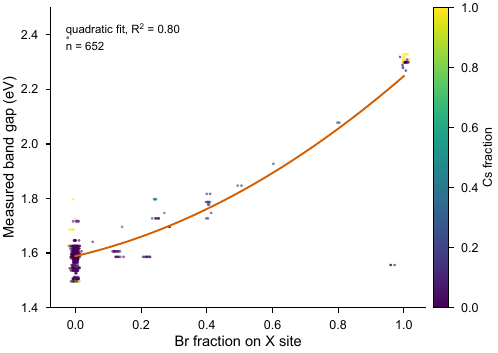}
\caption{\textbf{Measured band gap versus bromide fraction.} Lead-halide absorbers of the full release with a measured band gap (n $=$ \krEgModelN{}), coloured by the Cs fraction on the A site; points are jittered horizontally. The quadratic fit ($R^{2}$ $=$ \krEgBrRtwo{}) reproduces the bowing of the mixed-halide gap and is the composition-to-gap model used in the inverse design.}
\label{fig:S3}
\end{figure}

\begin{figure}[htbp]
\centering
\includegraphics[width=0.85\linewidth]{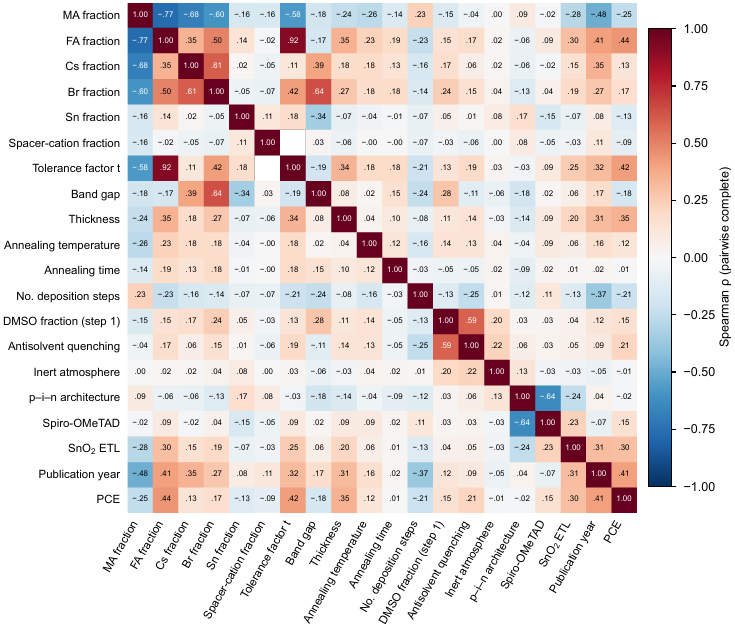}
\caption{\textbf{Spearman rank correlations among selected descriptors, the publication year and PCE} (full release, pairwise complete observations). No single descriptor correlates with PCE beyond $|\rho|$ $=$ \krMaxAbsRhoPCE{} (\krMaxAbsRhoPCEvar{}), while several descriptors are strongly correlated with one another and with the publication year.}
\label{fig:S4}
\end{figure}

\section{Model benchmark and validation}

\begin{figure}[htbp]
\centering
\includegraphics[width=0.85\linewidth]{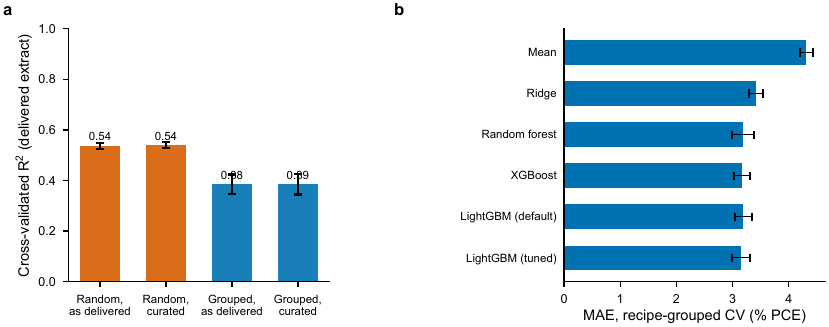}
\caption{\textbf{Validation protocols on the delivered extract.} (a) Cross-validated $R^{2}$ of the tuned LightGBM model under random and recipe-grouped folds, with the imputation sentinels kept as delivered or reverted to missing values. (b) Mean absolute error of all models under recipe-grouped folds (sentinels reverted). Error bars: standard deviation over five folds.}
\label{fig:S5}
\end{figure}

\begin{figure}[htbp]
\centering
\includegraphics[width=0.6\linewidth]{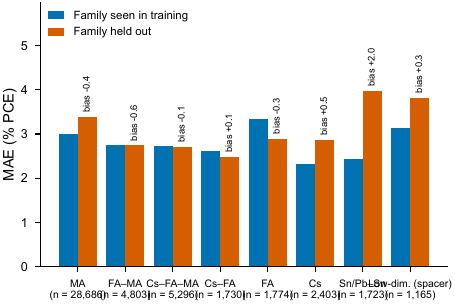}
\caption{\textbf{Extrapolation to unseen chemistries.} Mean absolute error for each A-site family when the family is seen in training (publication-grouped out-of-fold error) and when the entire family is held out; the annotation gives the mean signed error of the held-out prediction.}
\label{fig:S6}
\end{figure}

\begin{figure}[htbp]
\centering
\includegraphics[width=0.85\linewidth]{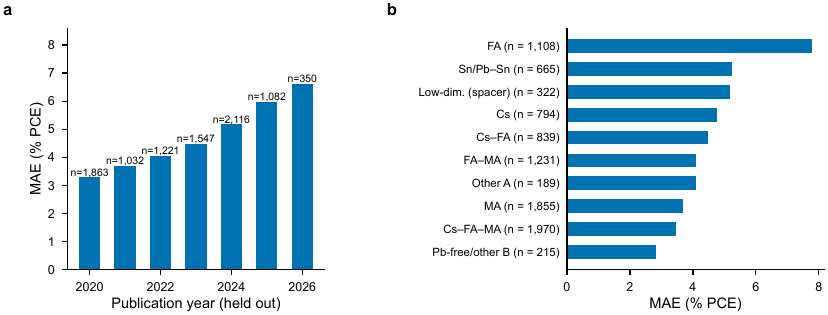}
\caption{\textbf{Temporal hold-out by year and by A-site family.} Mean absolute error of the tuned MDY model on the devices from publications after \krYearCut{}, (a) per publication year and (b) per family (families with at least 30 held-out devices).}
\label{fig:S7}
\end{figure}

Table~\ref{tab:cv_nomad} reports the cross-validation results on the development set for all protocols, descriptor sets and models, Table~\ref{tab:temporal} the temporal hold-out, Table~\ref{tab:hp} the selected hyper-parameters, and Table~\ref{tab:cv_csv} the corresponding benchmark on the delivered extract. Figs.~\ref{fig:S5}--\ref{fig:S7} illustrate the leakage test on the extract, the extrapolation to held-out chemical families and the breakdown of the temporal test by year and family.

\section{Interpretation}

\begin{figure}[htbp]
\centering
\includegraphics[width=0.75\linewidth]{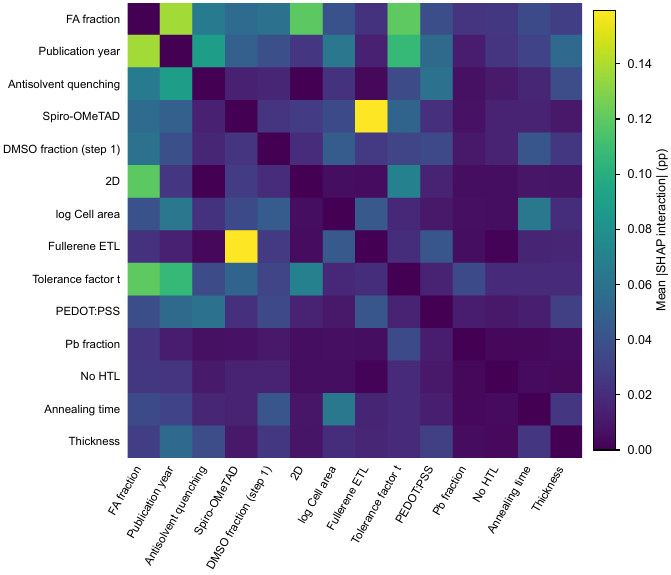}
\caption{\textbf{Pairwise SHAP interaction strengths} among the 14 most important descriptors (mean absolute interaction value on 300 random devices, computed from a compact surrogate model of 400 trees with 31 leaves fitted to the same data, whose predictions correlate with those of the tuned model with $R^{2}$ $=$ krSurrogateRtwoDev{}). The strongest pair is \krInterTopA{} $\times$ \krInterTopB{} (\krInterTopVal{}\,pp); the full ranking is given in Table~\ref{tab:inter}.}
\label{fig:S8}
\end{figure}

\begin{figure}[htbp]
\centering
\includegraphics[width=0.85\linewidth]{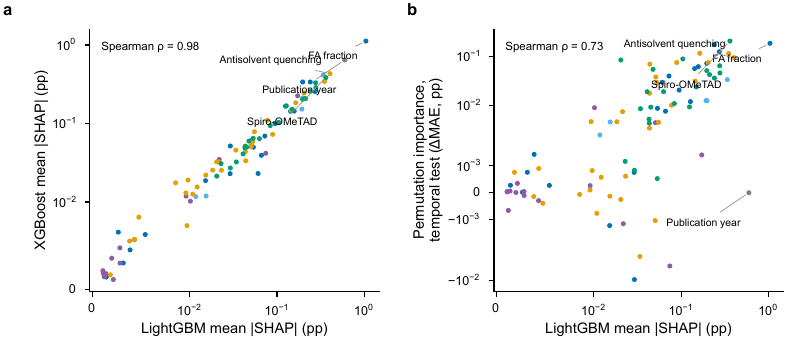}
\caption{\textbf{Robustness of the importance ranking.} LightGBM mean absolute SHAP values against (a) the same quantity for an XGBoost model fitted to the same data (Spearman $\rho$ $=$ \krRhoShapXgb{}) and (b) permutation importance of the development-set model on the temporal hold-out ($\rho$ $=$ \krRhoShapPerm{}). Colours follow the descriptor groups of the main text.}
\label{fig:S9}
\end{figure}

Table~\ref{tab:shap} lists the 25 most important descriptors and Table~\ref{tab:enrich} the complete set of year-stratified odds ratios.

\section{Inverse design}

\begin{figure}[htbp]
\centering
\includegraphics[width=0.85\linewidth]{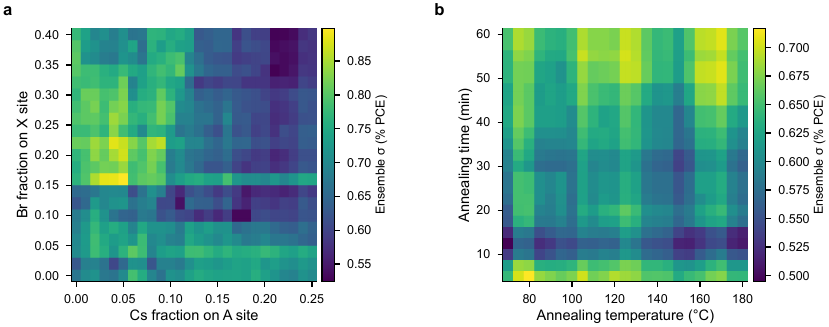}
\caption{\textbf{Ensemble uncertainty of the design maps.} Standard deviation of the predicted PCE across the 16 bootstrapped models for the composition (a) and annealing (b) maps of Fig.~5 of the main text.}
\label{fig:S10}
\end{figure}

Table~\ref{tab:designs} lists the top designs for both stacks. The applicability-domain threshold (95th percentile of the mean standardized distance to the five nearest real recipes) is \krAdThreshold{}; \krDesnipFracOOD{}\% (n--i--p) and \krDespinFracOOD{}\% (p--i--n) of the evaluated candidates fell outside it. The best out-of-domain candidates reached predicted means of \krDesnipMuOODmax{}\% and \krDespinMuOODmax{}\%, illustrating the optimistic extrapolation that the domain constraint is designed to suppress.

\section{Supplementary tables}
\begin{table}[htbp]
\caption{Imputation audit of the delivered extract. For each numerical field, the modal value, the number and share of records carrying it, the count of the second most frequent value, their ratio and the column median. The coincidence of mode and median together with the excess over the runner-up identifies column-wise median/mode imputation.}
\label{tab:sentinel}
\centering\small
\begin{tabular}{lrrrrrr}
\toprule
Field & Modal value & Records at mode & Share & Runner-up count & Mode/runner-up & Median \\
\midrule
Band gap (eV) & 1.6 & 33,556 & 77.3\% & 1,054 & 31.8 & 1.6 \\
Thickness (nm) & 360 & 29,867 & 68.8\% & 1,946 & 15.3 & 360 \\
Additive concentration & 0.06 & 40,364 & 93.0\% & 395 & 102.2 & 0.06 \\
Annealing temperature ($^{\circ}$C) & 100 & 35,109 & 80.9\% & 1,069 & 32.8 & 100 \\
Annealing time (min) & 15 & 20,147 & 46.4\% & 7,752 & 2.6 & 15 \\
PCE (\%) & 12.8 & 1,143 & 2.6\% & 190 & 6.0 & 12.8 \\
\bottomrule
\end{tabular}
\end{table}

\begin{table}[htbp]
\caption{Record attrition during curation of the delivered extract.}
\label{tab:attr_csv}
\centering\small
\begin{tabular}{lr}
\toprule
Curation step (delivered extract) & Records \\
\midrule
Delivered records & 43,398 \\
Imputed target removed & 42,255 \\
0 < PCE $\leq$ 28 \% & 42,165 \\
Parsable composition & 41,846 \\
\bottomrule
\end{tabular}
\end{table}

\begin{table}[htbp]
\caption{Device attrition during curation of the full NOMAD release of the Perovskite Solar Cell Database.}
\label{tab:attr_nomad}
\centering\small
\begin{tabular}{lr}
\toprule
Curation step (full release) & Devices \\
\midrule
NOMAD records & 51,651 \\
PCE reported & 50,568 \\
Single cells (no modules) & 50,568 \\
1-sun AM1.5 illumination & 50,192 \\
0 < PCE $\leq$ 28\% & 50,118 \\
Parsable composition & 48,960 \\
\bottomrule
\end{tabular}
\end{table}

\begin{table}[htbp]
\caption{Basis on which the band gap is reported in the full release. Only measured values (absorption onset, Tauc analysis, EQE, photoluminescence) are used as descriptors.}
\label{tab:egbasis}
\centering\small
\begin{tabular}{lr}
\toprule
Stated basis of the band gap & Devices \\
\midrule
Unknown & 27,068 \\
Composition & 21,314 \\
Absorption & 744 \\
Literature & 385 \\
EQE & 361 \\
Absorption Tauc-plot & 226 \\
UPS & 10 \\
Absorption Tauc-plot | UPS & 6 \\
absorption & 4 \\
\bottomrule
\end{tabular}
\end{table}

\begin{longtable}{lll}
\caption{Descriptors used in the models, grouped as in the main text. Names refer to the columns of the curated tables.}\label{tab:descriptors}\\
\toprule
Group & Descriptor & Name \\
\midrule
\endfirsthead
\toprule
Group & Descriptor & Name \\
\midrule
\endhead
Composition & MA fraction & \texttt{frac\_MA} \\
Composition & FA fraction & \texttt{frac\_FA} \\
Composition & Cs fraction & \texttt{frac\_Cs} \\
Composition & Rb/K/Na fraction & \texttt{frac\_alkali} \\
Composition & GA fraction & \texttt{frac\_GA} \\
Composition & Spacer-cation fraction & \texttt{frac\_spacer} \\
Composition & Other A fraction & \texttt{frac\_A\_other} \\
Composition & Pb fraction & \texttt{frac\_Pb} \\
Composition & Sn fraction & \texttt{frac\_Sn} \\
Composition & Other B fraction & \texttt{frac\_B\_other} \\
Composition & I fraction & \texttt{frac\_I} \\
Composition & Br fraction & \texttt{frac\_Br} \\
Composition & Cl fraction & \texttt{frac\_Cl} \\
Composition & Other X fraction & \texttt{frac\_X\_other} \\
Composition & A/B ratio & \texttt{ratio\_A\_B} \\
Composition & X/B ratio & \texttt{ratio\_X\_B} \\
Composition & No. A-site species & \texttt{n\_A\_species} \\
Composition & Multilayer absorber & \texttt{multilayer} \\
Composition & Tolerance factor t & \texttt{tol\_factor} \\
Composition & Octahedral factor $\mu$ & \texttt{oct\_factor} \\
Structure \& optics & Band gap & \texttt{Eg} \\
Structure \& optics & Thickness & \texttt{thickness} \\
Structure \& optics & 2D & \texttt{dim\_2D} \\
Structure \& optics & 3D & \texttt{dim\_3D} \\
Structure \& optics & 2D/3D mixture & \texttt{dim\_2D3D} \\
Additives & Additive reported & \texttt{add\_reported} \\
Additives & Explicitly undoped & \texttt{add\_undoped} \\
Additives & No. additives & \texttt{n\_additives} \\
Additives & log Additive conc. & \texttt{log\_add\_conc} \\
Additives & Chloride additive & \texttt{add\_chloride} \\
Additives & Thiocyanate additive & \texttt{add\_thiocyanate} \\
Additives & Alkali-salt additive & \texttt{add\_alkali} \\
Additives & SnF$_2$ additive & \texttt{add\_SnF2} \\
Additives & Acid additive & \texttt{add\_acid} \\
Additives & Ammonium-spacer additive & \texttt{add\_ammonium\_spacer} \\
Additives & Lewis-base additive & \texttt{add\_lewis\_base} \\
Additives & Polymer additive & \texttt{add\_polymer} \\
Additives & Carbon/nanoparticle additive & \texttt{add\_carbon\_nano} \\
Additives & Acetate additive & \texttt{add\_acetate} \\
Additives & Water additive & \texttt{add\_water} \\
Processing & No. deposition steps & \texttt{n\_steps} \\
Processing & No. solution steps & \texttt{n\_solvent\_steps} \\
Processing & DMF & \texttt{sol\_DMF} \\
Processing & DMSO & \texttt{sol\_DMSO} \\
Processing & GBL & \texttt{sol\_GBL} \\
Processing & NMP & \texttt{sol\_NMP} \\
Processing & 2-ME & \texttt{sol\_2ME} \\
Processing & Other solvent & \texttt{sol\_other} \\
Processing & Solvent-free step & \texttt{sol\_none} \\
Processing & Solvent unreported & \texttt{sol\_unknown} \\
Processing & IPA in later step (two-step) & \texttt{sol\_IPA\_later} \\
Processing & DMSO fraction (step 1) & \texttt{frac\_DMSO\_step1} \\
Processing & Inert atmosphere & \texttt{atm\_inert} \\
Processing & Ambient air & \texttt{atm\_air} \\
Processing & Dry air & \texttt{atm\_dry\_air} \\
Processing & Vacuum & \texttt{atm\_vacuum} \\
Processing & Atmosphere unreported & \texttt{atm\_unknown} \\
Processing & Annealing temperature & \texttt{T\_anneal} \\
Processing & Annealing time & \texttt{t\_anneal} \\
Processing & Spin coating & \texttt{proc\_spin} \\
Processing & Vapour deposition & \texttt{proc\_evap} \\
Processing & Blade/slot-die coating & \texttt{proc\_blade\_slot} \\
Processing & Spray coating & \texttt{proc\_spray} \\
Processing & Sequential (two-step) route & \texttt{proc\_two\_step\_seq} \\
Processing & Antisolvent quenching & \texttt{quench} \\
Processing & Chlorobenzene quench & \texttt{quench\_chlorobenzene} \\
Processing & Diethyl ether quench & \texttt{quench\_ether} \\
Processing & Toluene quench & \texttt{quench\_toluene} \\
Processing & Ethyl acetate/anisole quench & \texttt{quench\_acetate\_anisole} \\
Processing & Solvent annealing & \texttt{solvent\_annealing} \\
Device stack & p--i--n architecture & \texttt{arch\_pin} \\
Device stack & Mesoporous TiO$_2$ & \texttt{etl\_TiO2\_mp} \\
Device stack & Compact TiO$_2$ & \texttt{etl\_TiO2\_c} \\
Device stack & SnO$_2$ ETL & \texttt{etl\_SnO2} \\
Device stack & Fullerene ETL & \texttt{etl\_fullerene} \\
Device stack & ZnO ETL & \texttt{etl\_ZnO} \\
Device stack & No ETL & \texttt{etl\_none} \\
Device stack & Spiro-OMeTAD & \texttt{htl\_spiro} \\
Device stack & PTAA & \texttt{htl\_PTAA} \\
Device stack & PEDOT:PSS & \texttt{htl\_PEDOT} \\
Device stack & NiO$_x$ & \texttt{htl\_NiO} \\
Device stack & SAM hole contact & \texttt{htl\_SAM} \\
Device stack & P3HT & \texttt{htl\_P3HT} \\
Device stack & Cu-based HTL & \texttt{htl\_Cu} \\
Device stack & No HTL & \texttt{htl\_none} \\
Device stack & Au contact & \texttt{bc\_Au} \\
Device stack & Ag contact & \texttt{bc\_Ag} \\
Device stack & Carbon contact & \texttt{bc\_carbon} \\
Device stack & Al/Cu contact & \texttt{bc\_Al\_Cu} \\
Device stack & Flexible substrate & \texttt{flexible} \\
Device stack & log Cell area & \texttt{log\_area} \\
Publication & Publication year & \texttt{year} \\
\bottomrule
\end{longtable}

\begin{table}[htbp]
\caption{Five-fold cross-validation on the development set (publications up to the temporal cut) for every protocol, descriptor set and model. Mean and standard deviation over folds.}
\label{tab:cv_nomad}
\centering\small
\resizebox{\linewidth}{!}{\begin{tabular}{lllrrrrrrrr}
\toprule
Protocol & Descriptors & Model & MAE & MAE sd & RMSE & RMSE sd & $R^2$ & $R^2$ sd & $\rho$ & $\rho$ sd \\
\midrule
Paper-grouped CV & M & LightGBM (tuned) & 3.24 & 0.09 & 4.19 & 0.08 & 0.34 & 0.02 & 0.58 & 0.02 \\
Paper-grouped CV & MD & LightGBM (tuned) & 2.94 & 0.08 & 3.85 & 0.08 & 0.44 & 0.01 & 0.66 & 0.00 \\
Paper-grouped CV & MDY & LightGBM (tuned) & 2.90 & 0.09 & 3.81 & 0.10 & 0.46 & 0.02 & 0.67 & 0.00 \\
Paper-grouped CV & MDY & Mean baseline & 4.27 & 0.04 & 5.17 & 0.07 & -0.00 & 0.00 & -- & -- \\
Paper-grouped CV & MDY & Random forest & 2.97 & 0.07 & 3.89 & 0.09 & 0.43 & 0.01 & 0.65 & 0.00 \\
Paper-grouped CV & MDY & Ridge & 3.20 & 0.09 & 4.10 & 0.17 & 0.37 & 0.04 & 0.62 & 0.01 \\
Paper-grouped CV & MDY & XGBoost & 2.94 & 0.09 & 3.85 & 0.10 & 0.44 & 0.02 & 0.66 & 0.00 \\
Random CV & MDY & LightGBM (tuned) & 2.09 & 0.02 & 2.88 & 0.03 & 0.69 & 0.01 & 0.83 & 0.00 \\
Recipe-grouped CV & MDY & LightGBM (tuned) & 2.55 & 0.03 & 3.44 & 0.07 & 0.56 & 0.02 & 0.74 & 0.01 \\
\bottomrule
\end{tabular}}
\end{table}

\begin{table}[htbp]
\caption{Performance on the temporal hold-out (all devices from publications after the cut year).}
\label{tab:temporal}
\centering\small
\begin{tabular}{llrrrr}
\toprule
Model & Descriptors & MAE & RMSE & $R^2$ & $\rho$ \\
\midrule
Mean baseline & MDY & 6.93 & 7.85 & -0.74 & -- \\
Ridge & MDY & 3.92 & 4.90 & 0.32 & 0.55 \\
Random forest & MDY & 5.10 & 6.11 & -0.05 & 0.48 \\
XGBoost & MDY & 4.44 & 5.61 & 0.11 & 0.54 \\
LightGBM (tuned) & M & 5.46 & 6.65 & -0.25 & 0.34 \\
LightGBM (tuned) & MD & 4.58 & 5.65 & 0.10 & 0.54 \\
LightGBM (tuned) & MDY & 4.50 & 5.57 & 0.13 & 0.54 \\
LightGBM (tuned, detrended) & MDY & 3.36 & 4.48 & 0.43 & 0.66 \\
\bottomrule
\end{tabular}
\end{table}

\begin{table}[htbp]
\caption{LightGBM hyper-parameters selected by Optuna (publication-grouped inner cross-validation on the development set).}
\label{tab:hp}
\centering\small
\begin{tabular}{lr}
\toprule
Hyper-parameter & Value \\
\midrule
\texttt{n\_estimators} & 1200 \\
\texttt{learning\_rate} & 0.0157 \\
\texttt{num\_leaves} & 220 \\
\texttt{min\_child\_samples} & 7 \\
\texttt{subsample} & 0.922 \\
\texttt{colsample\_bytree} & 0.464 \\
\texttt{reg\_lambda} & 0.8 \\
\texttt{reg\_alpha} & 0.675 \\
\texttt{subsample\_freq} & 1 \\
\bottomrule
\end{tabular}
\end{table}

\begin{table}[htbp]
\caption{Five-fold cross-validation on the delivered extract: random versus recipe-grouped folds, with the imputation sentinels kept (as delivered) or reverted to missing (curated).}
\label{tab:cv_csv}
\centering\small
\begin{tabular}{llrrrr}
\toprule
Protocol & Model & MAE & MAE sd & $R^2$ & $R^2$ sd \\
\midrule
Grouped CV, as delivered & LightGBM (tuned) & 3.15 & 0.15 & 0.38 & 0.04 \\
Grouped CV, as delivered & Random forest & 3.19 & 0.17 & 0.36 & 0.04 \\
Grouped CV, curated & LightGBM (default) & 3.19 & 0.15 & 0.37 & 0.03 \\
Grouped CV, curated & LightGBM (tuned) & 3.15 & 0.16 & 0.39 & 0.04 \\
Grouped CV, curated & Mean baseline & 4.31 & 0.12 & -0.00 & 0.00 \\
Grouped CV, curated & Random forest & 3.19 & 0.20 & 0.36 & 0.05 \\
Grouped CV, curated & Ridge & 3.42 & 0.12 & 0.32 & 0.04 \\
Grouped CV, curated & XGBoost & 3.16 & 0.15 & 0.37 & 0.04 \\
Random CV, as delivered & LightGBM (tuned) & 2.67 & 0.05 & 0.54 & 0.01 \\
Random CV, as delivered & Random forest & 2.54 & 0.05 & 0.56 & 0.02 \\
Random CV, curated & LightGBM (tuned) & 2.66 & 0.05 & 0.54 & 0.01 \\
Random CV, curated & Random forest & 2.54 & 0.05 & 0.56 & 0.01 \\
\bottomrule
\end{tabular}
\end{table}

\begin{table}[htbp]
\caption{Extrapolation to unseen chemistries: mean absolute error when a whole A-site family is held out of training, compared with the publication-grouped out-of-fold error for the same devices.}
\label{tab:family}
\centering\small
\begin{tabular}{lrrrr}
\toprule
A-site family & Devices & MAE, family held out & MAE, family in training & Mean bias, held out \\
\midrule
MA & 28,686 & 3.39 & 3.01 & -0.42 \\
FA--MA & 4,803 & 2.74 & 2.76 & -0.63 \\
Cs--FA--MA & 5,296 & 2.71 & 2.73 & -0.07 \\
Cs--FA & 1,730 & 2.48 & 2.61 & +0.10 \\
FA & 1,774 & 2.90 & 3.34 & -0.30 \\
Cs & 2,403 & 2.87 & 2.33 & +0.51 \\
Sn/Pb--Sn & 1,723 & 3.97 & 2.44 & +1.97 \\
Low-dim. (spacer) & 1,165 & 3.82 & 3.12 & +0.31 \\
\bottomrule
\end{tabular}
\end{table}

\begin{table}[htbp]
\caption{The 25 descriptors with the largest mean absolute Shapley value in the tuned MDY model.}
\label{tab:shap}
\centering\small
\begin{tabular}{llr}
\toprule
Descriptor & Group & Mean |SHAP| (pp) \\
\midrule
FA fraction & Composition & 1.035 \\
Publication year & Publication year & 0.593 \\
Antisolvent quenching & Processing & 0.402 \\
Spiro-OMeTAD & Device stack & 0.361 \\
DMSO fraction (step 1) & Processing & 0.348 \\
2D & Structure \& optics & 0.337 \\
log Cell area & Device stack & 0.277 \\
Fullerene ETL & Device stack & 0.275 \\
Tolerance factor t & Composition & 0.273 \\
PEDOT:PSS & Device stack & 0.240 \\
Pb fraction & Composition & 0.239 \\
No HTL & Device stack & 0.211 \\
Annealing time & Processing & 0.204 \\
Thickness & Structure \& optics & 0.197 \\
Octahedral factor $\mu$ & Composition & 0.196 \\
SnO$_2$ ETL & Device stack & 0.196 \\
2D/3D mixture & Structure \& optics & 0.192 \\
No. additives & Additives & 0.172 \\
Annealing temperature & Processing & 0.163 \\
I fraction & Composition & 0.157 \\
PTAA & Device stack & 0.149 \\
DMSO & Processing & 0.144 \\
No. A-site species & Composition & 0.142 \\
MA fraction & Composition & 0.128 \\
Compact TiO$_2$ & Device stack & 0.124 \\
\bottomrule
\end{tabular}
\end{table}

\begin{table}[htbp]
\caption{The 15 strongest pairwise SHAP interactions (surrogate model).}
\label{tab:inter}
\centering\small
\begin{tabular}{llr}
\toprule
Descriptor 1 & Descriptor 2 & Mean |interaction| (pp) \\
\midrule
Fullerene ETL & Spiro-OMeTAD & 0.159 \\
FA fraction & Publication year & 0.137 \\
FA fraction & Tolerance factor t & 0.120 \\
FA fraction & 2D & 0.119 \\
MA fraction & FA fraction & 0.115 \\
Tolerance factor t & Publication year & 0.107 \\
Antisolvent quenching & Publication year & 0.089 \\
MA fraction & Publication year & 0.082 \\
FA fraction & 2D/3D mixture & 0.070 \\
Tolerance factor t & 2D & 0.070 \\
FA fraction & Antisolvent quenching & 0.065 \\
Annealing time & log Cell area & 0.064 \\
log Cell area & Publication year & 0.063 \\
Compact TiO$_2$ & Fullerene ETL & 0.063 \\
Octahedral factor $\mu$ & Publication year & 0.063 \\
\bottomrule
\end{tabular}
\end{table}

\begin{table}[htbp]
\caption{Mantel--Haenszel odds ratios of within-year top-decile performance for binary design choices (recipe level, lead-based absorbers), with Benjamini--Hochberg adjusted $p$-values.}
\label{tab:enrich}
\centering\small
\begin{tabular}{llrrrrr}
\toprule
Design choice & Group & Prevalence & OR & 95\% CI low & 95\% CI high & $q$ (FDR) \\
\midrule
FA-rich A site ($\geq$ 50\%) & Composition & 29.9\% & 5.51 & 4.95 & 6.13 & 0 \\
Mixed A-site cations & Composition & 32.1\% & 3.81 & 3.44 & 4.22 & 0 \\
Alkali-salt additive & Additives & 1.7\% & 2.73 & 2.13 & 3.52 & 7.1e-16 \\
Rb/K/Na on A site & Composition & 0.6\% & 2.62 & 1.76 & 3.88 & 1.1e-06 \\
SnO$_2$ ETL & Device stack & 15.7\% & 2.51 & 2.24 & 2.81 & 0 \\
DMSO in precursor & Processing & 46.9\% & 2.38 & 2.15 & 2.63 & 0 \\
Antisolvent quenching & Processing & 42.5\% & 2.18 & 1.98 & 2.40 & 0 \\
Spiro-OMeTAD & Device stack & 48.1\% & 2.16 & 1.97 & 2.37 & 0 \\
Br on X site & Composition & 30.3\% & 2.11 & 1.92 & 2.32 & 0 \\
Chlorobenzene quench & Processing & 22.4\% & 2.05 & 1.85 & 2.26 & 0 \\
2-ME precursor solvent & Processing & 0.3\% & 1.93 & 1.02 & 3.67 & 0.055 \\
PTAA & Device stack & 6.1\% & 1.90 & 1.63 & 2.22 & 0 \\
Thiocyanate additive & Additives & 0.8\% & 1.84 & 1.24 & 2.72 & 0.0027 \\
Diethyl ether quench & Processing & 5.6\% & 1.71 & 1.45 & 2.02 & 1.1e-10 \\
Ethyl acetate/anisole quench & Processing & 2.5\% & 1.64 & 1.29 & 2.08 & 8.1e-05 \\
Cs on A site & Composition & 24.2\% & 1.57 & 1.41 & 1.74 & 0 \\
SAM hole contact & Device stack & 2.0\% & 1.26 & 0.91 & 1.75 & 0.19 \\
Inert atmosphere & Processing & 41.1\% & 1.23 & 1.12 & 1.35 & 1.3e-05 \\
Lewis-base additive & Additives & 0.7\% & 1.17 & 0.71 & 1.92 & 0.62 \\
Mesoporous TiO$_2$ & Device stack & 26.4\% & 1.01 & 0.91 & 1.12 & 0.9 \\
Two-step deposition & Processing & 24.1\% & 0.99 & 0.89 & 1.10 & 0.87 \\
Chloride additive & Additives & 12.5\% & 0.98 & 0.85 & 1.12 & 0.77 \\
Ammonium-spacer additive & Additives & 1.0\% & 0.92 & 0.59 & 1.44 & 0.77 \\
NiO$_x$ & Device stack & 7.2\% & 0.87 & 0.72 & 1.04 & 0.16 \\
Solvent annealing & Processing & 1.3\% & 0.84 & 0.55 & 1.27 & 0.49 \\
Ambient air & Processing & 13.6\% & 0.68 & 0.59 & 0.79 & 4.3e-07 \\
p--i--n architecture & Device stack & 30.3\% & 0.61 & 0.55 & 0.68 & 0 \\
Vapour deposition & Processing & 3.0\% & 0.52 & 0.37 & 0.73 & 0.00016 \\
PEDOT:PSS & Device stack & 14.3\% & 0.21 & 0.17 & 0.27 & 0 \\
Carbon contact & Device stack & 6.0\% & 0.06 & 0.03 & 0.11 & 0 \\
\bottomrule
\end{tabular}
\end{table}

\begin{table}[htbp]
\caption{Top predicted designs per device stack (distinct recipes within the applicability domain), with the ensemble mean and spread of predicted PCE and the predicted current--voltage metrics.}
\label{tab:designs}
\centering\small
\resizebox{\linewidth}{!}{\begin{tabular}{lrrrrrrrrrrrrrrrrrr}
\toprule
Stack & Cs & FA & MA & Rb/K & Br & $E_g$ (eV) & Thickness (nm) & $T$ ($^{\circ}$C) & $t$ (min) & Steps & Solvent & Antisolvent & Atmosphere & $\mu$ (\%) & $\sigma$ (\%) & $V_{oc}$ (V) & $J_{sc}$ (mA cm$^{-2}$) & FF \\
\midrule
n--i--p & 0.03 & 0.92 & 0.02 & 0.03 & 0.03 & 1.55 & 800 & 80 & 5 & 2 & DMF:DMSO & none & inert & 26.1 & 0.7 & 1.10 & 25.0 & 0.78 \\
n--i--p & 0.04 & 0.93 & 0.00 & 0.03 & 0.02 & 1.55 & 800 & 130 & 10 & 2 & DMF:DMSO & none & inert & 25.9 & 0.6 & 1.11 & 23.9 & 0.78 \\
n--i--p & 0.02 & 0.95 & 0.00 & 0.03 & 0.02 & 1.54 & 800 & 110 & 10 & 2 & DMF:DMSO & none & inert & 25.7 & 0.5 & 1.10 & 24.5 & 0.77 \\
n--i--p & 0.03 & 0.94 & 0.00 & 0.03 & 0.03 & 1.55 & 800 & 150 & 10 & 2 & DMF:DMSO & none & inert & 25.7 & 0.6 & 1.10 & 24.0 & 0.78 \\
n--i--p & 0.00 & 0.87 & 0.13 & 0.00 & 0.01 & 1.51 & 800 & 70 & 10 & 2 & DMF:DMSO & none & inert & 25.0 & 0.5 & 1.11 & 23.4 & 0.78 \\
p--i--n & 0.04 & 0.89 & 0.02 & 0.05 & 0.05 & 1.55 & 800 & 90 & 10 & 2 & DMF:DMSO & none & inert & 26.8 & 0.6 & 1.14 & 24.3 & 0.79 \\
p--i--n & 0.01 & 0.86 & 0.08 & 0.05 & 0.03 & 1.52 & 800 & 110 & 10 & 2 & DMF:DMSO & none & inert & 26.2 & 0.6 & 1.13 & 23.9 & 0.78 \\
p--i--n & 0.01 & 0.92 & 0.02 & 0.05 & 0.03 & 1.54 & 800 & 130 & 20 & 2 & DMF:DMSO & none & inert & 26.3 & 0.7 & 1.12 & 24.0 & 0.77 \\
p--i--n & 0.03 & 0.87 & 0.05 & 0.05 & 0.01 & 1.52 & 800 & 70 & 30 & 2 & DMF:DMSO & none & inert & 26.2 & 0.7 & 1.13 & 23.6 & 0.77 \\
p--i--n & 0.03 & 0.86 & 0.06 & 0.05 & 0.02 & 1.52 & 800 & 90 & 10 & 2 & DMF & none & inert & 25.9 & 0.6 & 1.12 & 22.2 & 0.77 \\
\bottomrule
\end{tabular}}
\end{table}

\bibliographystyle{apsrev4-2}
\bibliography{Ref}
\end{document}